\documentclass[a4paper,fleqn]{cas-sc}

\usepackage[numbers]{natbib}
\usepackage[english]{babel}
\usepackage{caption}
\usepackage{placeins}
\usepackage{subcaption}
\usepackage[acronym, toc]{glossaries}

\newacronym{kgnn}{KGNN}{Kirchhoff-inspired Graph Neural Network}

\def\tsc#1{\csdef{#1}{\textsc{\lowercase{#1}}\xspace}}
\tsc{WGM}
\tsc{QE}
\tsc{EP}
\tsc{PMS}
\tsc{BEC}
\tsc{DE}

\begin{document}
\let\WriteBookmarks\relax
\def\floatpagepagefraction{1}
\def\textpagefraction{.001}

\shorttitle{Kirchhoff-inspired Graph Neural Network for Building Energy Modeling}

\shortauthors{Leandro Von Krannichfeldt et~al.}

\title [mode = title]{Kirchhoff-inspired Graph Neural Network for Building Energy Modeling}

%
\author[1,2]{Leandro Von Krannichfeldt}[type=editor,
                        orcid=0000-0001-8563-8086]

\cormark[1]


\ead{leandro.vonkrannichfeldt@epfl.ch}

\credit{Conceptualization, Methodology, Software, Investigation, Data curation,  Writing - original draft, Writing - review \& editing, Visualization}

\affiliation[1]{organization={EPFL},
    addressline={Route Cantonale}, 
    city={Lausanne},
    postcode={1015}, 
    country={Switzerland}}

\author[1]{Vinay Sharma}[type=editor,
                        orcid=0009-0005-1151-4634]
\credit{Conceptualization, Software, Writing - review \& editing, Resources}

\author[4]{Ján Drgoňa}[%
   ]
\credit{Supervision, Conceptualization, Writing - review \& editing, Resources}

\author[2, 3]{Kristina Orehounig}[%
   ]

\credit{Supervision, Conceptualization, Writing - review \& editing, Resources}

\affiliation[2]{organization={Swiss Federal Laboratories for Materials Science and Technology (Empa)},
    addressline={Überlandstrasse 126}, 
    city={Dübendorf},
    postcode={8600}, 
    country={Switzerland}}

\affiliation[3]{organization={Vienna University of Technology (TUW)},
    addressline={Karlsplatz 13}, 
    city={Vienna},
    postcode={1040}, 
    country={Austria}}

\affiliation[4]{organization={Johns Hopkins University (JHU)},
    addressline={N. Charles Street 3400}, 
    city={Baltimore},
    postcode={21218}, 
    country={USA}}

\author%
[1]
{Olga Fink}
\ead{olga.fink@epfl.ch}

\credit{Supervision, Conceptualization, Writing - original draft, Writing - review \& editing, Resources}

\cortext[cor1]{Corresponding author}

\begin{abstract}
Accurate multi-zone indoor temperature prediction supports energy-efficient building operation, but requires capturing thermal interactions whose effective behavior is difficult to specify in real buildings. Building topology identifies which zones exchange heat, while outdoor conditions, solar radiation, HVAC systems, and occupancy contribute through distinct physical mechanisms. Representing a building as a graph captures its connectivity, but does not by itself describe how these different sources contribute to temperature evolution. Prescribing heat-transfer equations introduces additional assumptions that may limit the model’s ability to capture unresolved or partially observed effects. The challenge is therefore to preserve the structure of thermal interactions while retaining sufficient flexibility to learn their behavior from measurements. We propose \gls*{kgnn}, a physics-informed graph neural network that preserves building topology, typed thermal interactions, and additive temperature updates within a heat-balance formulation, while learning edge-level heat-flow functions directly from data. Rooms, the outdoor environment, HVAC heating and cooling, HVAC ventilation, solar gains, and occupancy are represented as structured graph components, enabling distinct interaction mechanisms to be learned for different physical sources. We evaluate \gls*{kgnn} on an extensive real-world office-building dataset under varying data availability and operating conditions, comparing it against data-driven, physics-constrained, and graph-based baselines and conducting architectural ablations. The results demonstrate accurate and physically plausible multi-step predictions and show that more restrictive physical constraints can reduce predictive accuracy without necessarily improving physical consistency. These findings support preserving topology, interaction types, and heat-balance structure while learning the functions governing individual thermal contributions.
\end{abstract}


\begin{keywords}
Building Energy Modeling \sep Physics-informed Machine Learning \sep Graph Neural Networks \sep Temperature Prediction
\end{keywords}

\maketitle

\section{Introduction}

Building operation remains a major contributor to global energy demand and greenhouse-gas emissions, accounting for approximately 30\% of worldwide energy consumption and 26\% of CO\textsubscript{2} emissions over the past decade \cite{iea_buildings}. A substantial share of this demand originates from Heating, Ventilation, and Air Conditioning (HVAC) systems and other electrical equipment, emphasizing the need for effective strategies to improve operational energy efficiency. Building Energy Models (BEMs) support these strategies by predicting thermal dynamics and energy performance, allowing the consequences of operational and control decisions to be assessed. For multi-zone temperature prediction, these models must capture both heat exchange between rooms and the effects of outdoor conditions, HVAC operation, solar radiation, and occupancy. Modeling each zone independently may overlook spatial interactions and their evolution over time. Advances in sensing and digital infrastructure provide increasing access to operational measurements across the building. However, learning these interacting effects remains difficult when their physical relationships are only partially known and the available measurements are noisy or incomplete. Existing approaches differ in how they address this challenge, particularly in which thermal interactions they specify from physical knowledge and which they estimate from operational data.

Therefore, a central modeling challenge in forecasting indoor temperatures in multi-zone buildings comes from the thermal interactions across spatial scales \cite{huang_neural_2015, drgona_physics-constrained_2021}. Each zone not only responds to internal heat gains from occupants or external drivers from outdoor condition, but also depends on heat gains from shared HVAC systems as well as heat exchange with neighboring zones. The strength of these interactions and the rate at which each zone responds depends on room geometry and construction, including air volume, exposed surface area, and the thermal mass of walls and floors, while the area and construction of shared room walls or doors influence the strength of thermal coupling between neighboring zones \cite{energyplus}.
Traditional physics-based BEMs, such as EnergyPlus \cite{energyplus}, represent multi-zone thermal interactions through a coupled system of heat balance equations for zone air as well as building surfaces and can include nonlinear processes. They use building geometry and material properties to explicitly describe heat storage in walls and heat transfer through the envelope and shared zone partitions. By combining these calculations with models of internal gains, airflow, and HVAC operation, BEMs simulate temperature evolution across interconnected zones. However, the simulation accuracy strongly depends on the availability and quality of the building's physical description.
Reduced-order models like thermal resistance–capacitance (RC) models \cite{rc_model} reduce this dependence on detailed building descriptions by representing heat storage within zones and heat transfer between zones and their surroundings through effective thermal resistances and capacitances that can be estimated from operational measurements. Nevertheless, conventional fixed-parameter RC models assume that heat transfer across each resistance is proportional to the temperature difference between the connected zone nodes. This assumption can limit predictive accuracy when the effective relationship varies with operating conditions, such as changes in inter-zone airflow caused by door opening or ventilation control.
Machine Learning models such Feedforward Neural Network (FFNN) or Long Short-Term Memory (LSTM) \cite{deb_review_2021} address multi-zone temperature forecasting by directly learning relationships between measured operating conditions and zone temperatures without prescribing a heat-transfer equation for each interaction. By using temperature histories from multiple zones, they can capture dependencies between zones as well as zone-specific responses to shared heat gain drivers such as weather and HVAC operation. 

A learned dependency between zone temperatures can reflect heat exchange between rooms, a shared response to HVAC operation, or both. The zone-level heat balance represents these contributions as separate terms, some of which are difficult to quantify from a building description alone. For example, the heat delivered to a zone can differ from the nominal HVAC output, and opening a door can change the rate of heat exchange between adjacent rooms.
Physics-Informed Machine Learning offers a way to combine these two elements by embedding physical principles into data-driven models \cite{ma_review_2025, jiang_physics-informed_2025}. Existing approaches embed heat balance equations or thermal Resistance-Capacitance (RC) elements into neural architectures including Neural State Space Models \cite{drgona_physics-constrained_2021, mun_toward_2025} (NSSMs) and Physically Consistent Neural Network (PCNN) \cite{di_natale_towards_2023, xiao_building_2023}. Comparative studies suggest that the predictive benefits of incorporating physical knowledge depend on training data availability \cite{chen_sensitivity_2025}, building system complexity \cite{nguyen_comparative_2023}, and the choice of physical constraints \cite{vasisht_physics_2026}. These studies evaluate either separate models for individual zones or coupled whole-building models that represent inter-zone dependencies implicitly. An open question is whether explicitly encoding zone connectivity in a graph and assigning message-passing functions to specific thermal interactions improves multi-zone temperature forecasts.

To apply a zone-level heat balance across a building, the model must specify which heat exchanges and gains contribute to each zone. Graph-based models offer a natural representation of multi-zone buildings by explicitly encoding connections among thermal zones and between zones and building systems. Incorporating zone attributes and connection properties allows these models to reflect the building’s physical structure while learning thermal interactions between rooms and their responses to shared systems, such as HVAC systems serving multiple zones. Most studies use the building graph structure as inductive bias for learning spatial dependencies. For multi-zone indoor temperature forecasting, spatio-temporal graph neural networks typically combine Graph Convolutional layers (GCN) or Graph Attention layers (GAT)  with a temporal model such as an LSTM \cite{wang_distributed_2024, wang_spatio-temporal_2025} or a Gated Recurrent Unit (GRU) \cite{li_design_2024, wen_fast_2025, zhang_graph_2023, jia_temporal_2024} to capture spatial and temporal dependencies between sensors. 
Physics-informed graph-based models also incorporate knowledge of the underlying thermal dynamics. Prior approaches  add a physics-informed losses based on reduced-order models, whose effectiveness can depend on parameter calibration and loss weighting \cite{nagarathinam_phygics_2024,lee_forecasting_2025},  restrict the solution space  through physical parameter constraints \cite{jiang_physics-informed_2025, wang_scalable_2026}, or integrate a simplified first-order closed-form solution \cite{yang_physics-constrained_2024}. Moreover, these methods are predominantly demonstrated on simulated case studies \cite{nagarathinam_phygics_2024,lee_forecasting_2025,wang_scalable_2026}. The studies reviewed above leave open whether distinct thermal interactions can be learned as graph messages and combined through a zone-level heat balance. In particular, it remains to be established whether this architectural constraint improves multi-zone temperature forecasts on operational building data.

To address this research gap, we propose the \acrfull*{kgnn}, which embeds a nodal heat balance in the model architecture and learns individual heat-flow functions from operational data. We extend the physical graph topology to represent thermal zones, building systems, and sources of internal gains and outdoor disturbances, with distinct edge types for different thermal interactions. Interaction-specific neural network modules compute messages for heat exchange between rooms, heat exchange with the outdoors, HVAC heating and cooling, HVAC ventilation, solar gains, and occupancy gains. The nodal heat balance aggregates these contributions to update each zone’s temperature. The architecture uses an encode-process-decode structure and models the thermal dynamics as Markovian time-homogeneous. The learned  edge functions allow the model to capture complex thermal behavior, while the additive update allows each predicted temperature change to be decomposed into contributions from the modeled interactions.  
The main contribution of this work is as follows:

\begin{itemize}
  \item We propose the \gls*{kgnn}, which learns interaction-specific heat-flow functions through graph message passing and combines their contributions in a nodal heat balance to update each zone’s temperature.
  \item We construct a heterogeneous building graph that explicitly represent rooms, the outdoor environment, HVAC heating and cooling, HVAC ventilation, solar gains and occupancy as structured graph components, which lets \gls*{kgnn} learn distinct interaction mechanisms for the different physical sources while remaining applicable to complex real-world building dynamics.
  \item We evaluate \gls*{kgnn} on an extensive real-world office building dataset.  We benchmark multi-step forecasting accuracy against data-driven, physics-constrained, and graph-based baselines, use ablations to assess the contribution of individual architectural choices, and examine the physical plausibility of the predictions.
\end{itemize}

The remainder of this paper is organized as follows: The remaining part of Section 1 reviews related work. Section 2 outlines the proposed \gls*{kgnn} methodology. Section 3 introduces the data set-up and implementation details of \gls*{kgnn} and baseline models. Section 4 conducts the case studies. Finally, Section 5 draws conclusions and provides an outlook on future research.

\section{Related Work}
\subsection{Physics-informed machine learning}
In building thermal modeling, physical knowledge can be incorporated as a learning bias through the training objective, as an inductive bias through the model architecture, or through a combination of the two \cite{jiang_physics-informed_2025}.

A learning bias is introduced through a physics-informed loss that penalizes deviations from a heat balance equation or a reduced-order resistance–capacitance (RC) model.  This strategy has been used to train FFNNs \cite{gokhale_physics_2022, nagarathinam_pacman_2022, chen_physics-informed_2023, michalakopoulos_data-driven_2024} or  Deep Operator Network \cite{saeed_physics_2024}. However, employing the learning bias strategy often presents challenges in balancing accuracy with physical consistency.
An inductive bias is introduced by embedding physical knowledge directly into the model structure. For example, Latent Force Models integrate RC dynamics into the covariance function of a Gaussian Process \cite{ghosh_modeling_2015}, but are often limited by high computational complexity due to the inversion of the covariance matrix. 
Other directions explore the Neural State-Space Model (NSSM), where components of the traditional linear State-Space Model (SSM) are parameterized using FFNNs and LSTMs \cite{drgona_physics-constrained_2021, mun_toward_2025}. Additionally, physical constraints can be introduced into the loss function or model weights to ensure stability and dissipativity \cite{drgona_physics-constrained_2021}. Building upon this framework, several studies employ a Neural Ordinary Differential Equation (NODE) to solve the SSM formulation \cite{cui_decision-oriented_2024, taboga_neural_2024, he_flexible_2024, sabbagh_physics-informed_2026} or a Irreversible-Port Hamiltonian formulation \cite{zakwan_physically_2023}.
Despite these advances, ensuring physical consistency remains a challenge in aforementioned strategies. In contrast, \cite{di_natale_towards_2023} proposes Physically-Consistent Neural Network (PCNN), a parallel combination of a lumped RC model with a Residual Neural Network. Further, it incorporates hard constraints by featuring non-negative coefficients and conditions on input-to-output gradients, ensuring physical consistency concerning indoor temperature changes relative to heat sources. Expanding on this, a subsequent work developed an LSTM that incorporates these physical consistency conditions \cite{xiao_building_2023}. 
A key consideration is under which conditions incorporating physical knowledge provides tangible benefits. Several comparative studies report improvements in predictive accuracy, but indicate that these benefits depend on factors such as limited data availability and longer prediction horizons \cite{chen_sensitivity_2025}, the model type, physical properties to integrate, and building system complexity \cite{nguyen_comparative_2023} as well as control application \cite{wang_dual-phase_2026}. A recent large comparison study on a commercial-office simulator comparing linear SSM, FFNN, PCNN, NODE and NSSM, also reveals a trade-off between predictive accuracy and the physical consistency imposed through hard constraints \cite{vasisht_physics_2026}. These studies employ either individual models per thermal zone or coupled whole-building models in which inter-zone dependencies are represented implicitly. However, none of the compared model classes explicitly represents zone connectivity through a graph-based architecture with learned message-passing functions specific to the thermal interactions.

\subsection{Graph-based models}
In graph-based architectures building energy models, nodes can represent thermal zones, sensors, or energy-system components, and edges specify which nodes can exchange information. The graph construction determines where information can pass, while the predictive model determines how that information is used to forecast zone temperatures. The graph can be constructed from building system topology \cite{wang_spatio-temporal_2025, li_design_2024, jia_temporal_2024}, or inferred from statistical dependencies between sensor measurements, such as Pearson correlations \cite{zhang_graph_2023, berardi_spatio-temporal_2025}A further approach learns the adjacency matrix during model training \cite{wang_distributed_2024, wen_fast_2025}. 
To forecast temperatures over time, most approaches pair a graph layer that aggregates information across connected nodes with a temporal model. These spatiotemporal graph neural networks typically combine Graph Convolutional layers (GCN) or Graph Attention layers (GAT) with LSTM \cite{wang_distributed_2024, wang_spatio-temporal_2025}, GRU \cite{li_design_2024, wen_fast_2025, zhang_graph_2023, jia_temporal_2024} or temporal CNN \cite{berardi_spatio-temporal_2025}. A smaller set of studies complements the graph’s structural inductive bias with a learning bias, using balance equations to define which deviations from the expected physical behavior to penalize during training.

The choice of balance equations depends on the system being modeled. For HVAC state forecasting, PISTGNN \cite{lee_forecasting_2025} uses a physics-informed Diffusion Convolutional Neural Network (DCRNN) and a physics-informed loss penalizing violations of air-mass and energy conservation to forecast HVAC system states on a simulated system. A second DCRNN then learns the residual error of the physics-guided model, and its correction is added to the base forecast to improve accuracy. At the zone level, PhyGICS \cite{nagarathinam_phygics_2024} represents an open-plan space as a graph of interacting thermal zones served by individual AC units modeled with a Graph Attention Network. Its physics-informed loss penalizes residuals of coupled air-temperature, wall-temperature, window-temperature, and humidity.  Both studies evaluate their models on simulated data.
Physical knowledge can also provide an inductive bias by shaping the state-transition model itself.
ModNN \cite{jiang_modularized_2024, jiang_physics-informed_2025} proposes a nested NSSM that divides the heat balance into different RNN modules for external, internal, HVAC, and inter-zone heat-transfer effects, all combined by a MLP state-transition model. The model is trained using sequence prediction loss, while sign constraints are imposed to selected GRU and output-layer parameters to encourage physically plausible monotonic HVAC–temperature responses. For multi-zone applications, a GCN exchanges information  among zone models to estimate an inter-zone feature that is enters the state-transition model. The evaluation leaves the specific benefit and scalability of this graph component open.

The state transition can also be parameterized directly through a reduced-order thermal model. Yang et al. \cite{yang_physics-constrained_2024} represent zones as nodes and their physical thermal connections as edges. They uses physics-structured message passing to combine inter-zone heat transfer, outdoor conditions, and HVAC effects. The aggregated effects are passed through an MLP to estimate a zone-specific equivalent source temperature, which is then used in a first-order RC model to predict the  next zone temperatures. A physics-informed loss encourages larger zones to have longer thermal time constants. The formulation omits solar and occupancy gains.
At the level of inter-zone heat exchange, Wang et al. \cite{wang_scalable_2026} embed physical constraints in the graph diffusion operator. Their model combines multiscale causal temporal convolutions with graph diffusion that enforces nonnegative thermal conductances, positive heat capacities,  and equal-and-opposite energy transfer between adjacent zones. The model combines this architectural inductive bias with a learning bias through a gradient-monotonicity penalty that encourages monotonic temperature responses to HVAC inputs. The authors evaluate the model in a simulated case study.
While aforementioned approaches incorporate physical knowledge with physics-informed loss terms \cite{nagarathinam_phygics_2024,lee_forecasting_2025}, constrain the solution space through physical parameter restrictions \cite{jiang_physics-informed_2025,wang_scalable_2026}, or embed a simplified first-order closed-form solution \cite{yang_physics-constrained_2024}, it remains unexplored whether distinct thermal interactions can be learned as graph messages and integrated through a zone-level heat balance.

\section{Methodology}
In this section, we introduce the proposed \gls*{kgnn} methodology with graph definition, model architecture and computational steps.

\subsection{Overview}
The proposed \gls*{kgnn} is a discrete-time graph neural network structured around a nodal heat balance for multi-zone thermal dynamics in buildings. The underlying continuous-time dynamics are formulated as a graph-structured universal ordinary differential equation \cite{rackauckas_universal_2020}, where the heat balance equation is partly parametrized by a graph neural network. The model advances the zone temperatures in discrete time using forward Euler integration, applying the same update rule at each forecast step.. The architecture follows the encode–process–decode structure of graph network-based simulators \cite{sanchez-gonzalez_learning_2020}. Its augmented state includes the room temperature and source histories required by the encoder, making the model Markovian with respect to the augmented state.

We represent the building as a heterogeneous graph with edge types corresponding to distinct thermal interactions. Each edge type has its own learned nonlinear message function, and the nodal heat balance combines the resulting contributions to update each room’s temperature. The term \acrlong*{kgnn} refers to the Kirchhoff-inspired nodal aggregation of thermal interactions, analogous to the heat balance formulation used in thermal circuit models.

\begin{figure}[h]
	\centering
	\includegraphics[width=1.0\linewidth]{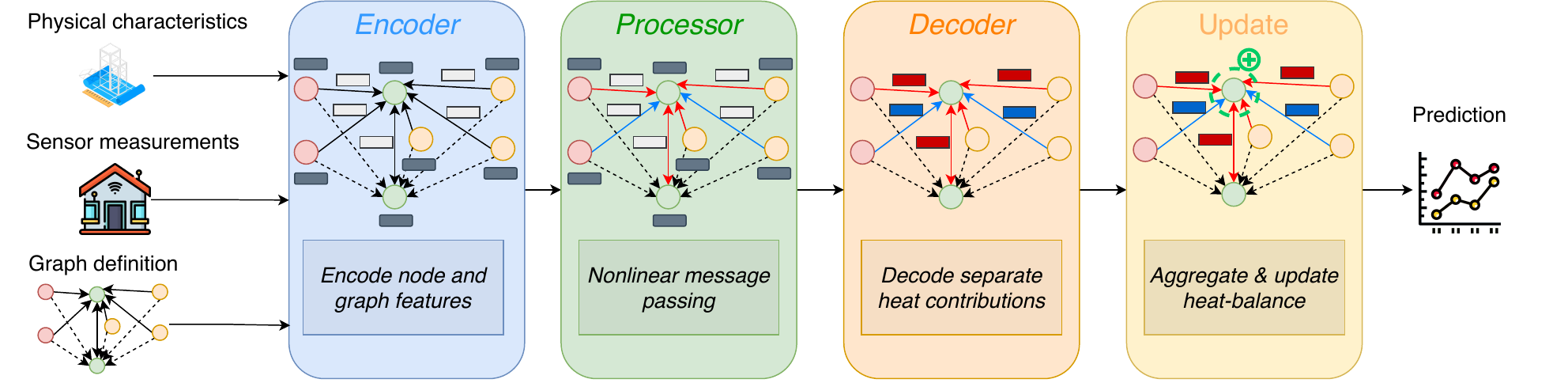}
	\caption{Overview of the \gls*{kgnn} methodology with input, computational model with encoder-processor-decoder steps and output.}
	\label{fig:KGNN_overview}
\end{figure}

\begin{figure}[h]
	\centering
	\includegraphics[width=0.7\linewidth]{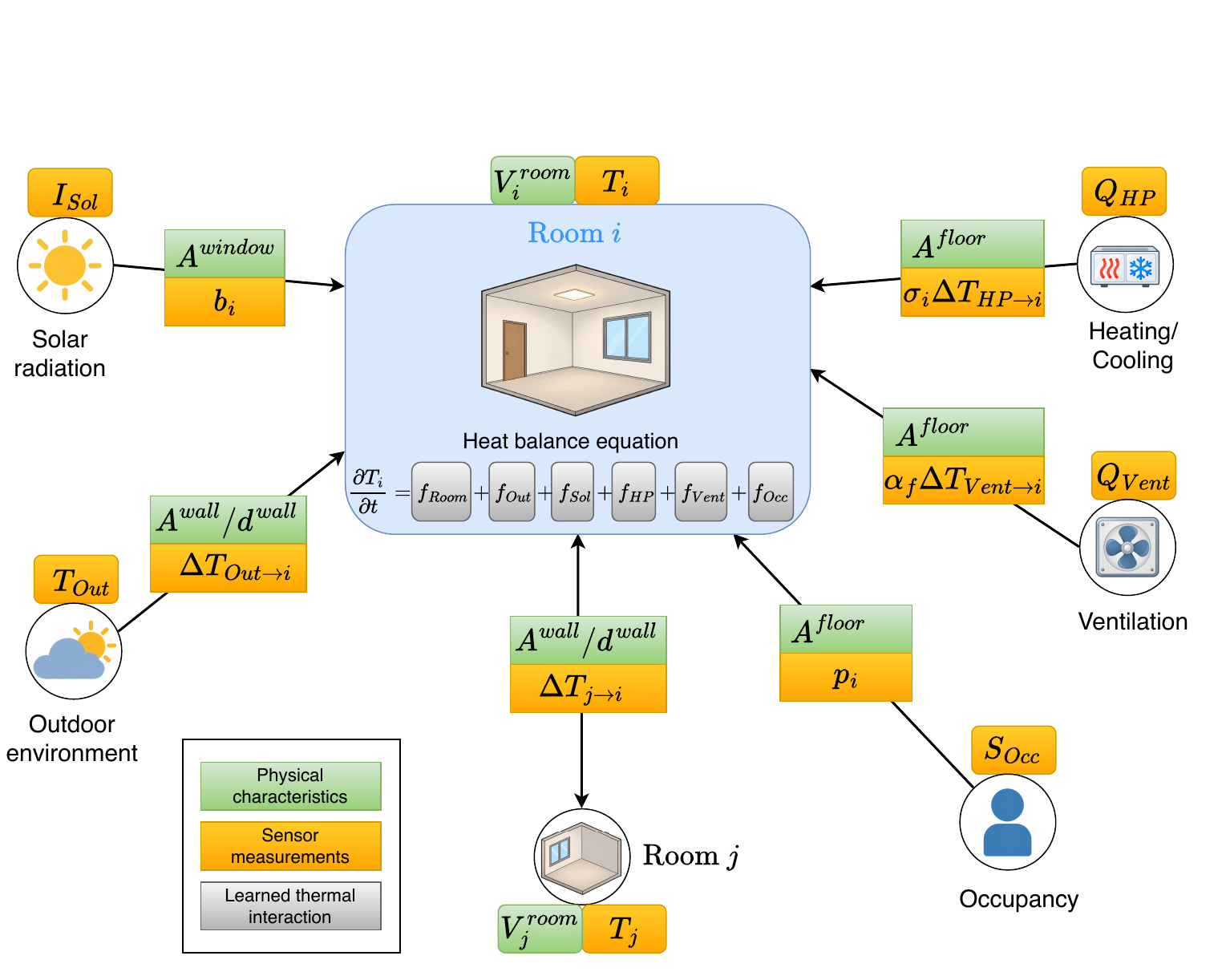}
	\caption{Components of the \gls*{kgnn} graph modeling exemplified on the heat balance equation of a room $i$. All source nodes contributing to the heat balance are represented by a state sensor measurement, and the corresponding edge defines the thermal interaction based on geometric properties as well as a sensor measurement characterizing the thermal interaction. The $\Delta T_{j \to i}$ denotes temperature difference between temperature at node $j$ and $i$. }
	\label{fig:KGNN_overview_new}
\end{figure}

The overview of the \gls*{kgnn} prediction pipeline is shown in Figure \ref{fig:KGNN_overview}. Physical room characteristics, sensor measurements and building graph definition are used as input for the encoder to produce a heterogeneous interaction graph with node and graph features, exhibited in Figure \ref{fig:KGNN_overview_new}.
The interaction graph consists of state nodes representing rooms and external source nodes encompassing outdoor environment, solar radiation, heating/cooling, ventilation and occupancy. The node features describe the state of the node in terms of a sensor measurement and  a physical property if applicable. In case of state nodes, the features contain indoor temperature and room volume. For the external source nodes, only a corresponding sensor measurement is taken as feature, such as outdoor temperature for the outdoor environment node, solar radiation for the solar radiation room or heating/cooling power for the HVAC heating/cooling node.
The graph edges represent the heat pathways through which adjacent room nodes or external source nodes affect the room temperature of a particular room.  The edge features describe the heat interaction through a driving sensor measurement and coupling properties of individual interactions. In case of edges between room nodes, the features are taken as the room temperature difference and the ratio between wall area and thickness. For the edges between external source nodes and room nodes, we utilize for example temperature difference between indoor and outdoor temperature and ratio between wall area and thickness for the outdoor environment edge, light illuminance factor and window area for the solar radiation edge or valve opening multiplied by the temperature difference between supply and indoor temperature as well as floor area for the HVAC heating/cooling node. 
These node and edge representations follow the physical interpretation of thermal networks, where the state of each domain determines its thermal condition, while heat exchange is governed by the driving forces and properties of the connecting pathways.
At each step, the encoder constructs node and edge embeddings from the heterogeneous interaction graph.
On this basis, the processor computes messages between the nodes using interaction-specific neural networks.
Afterwards, the decoder maps each message to a contribution to the receiving room’s temperature rate. These contributions are summed in the nodal heat balance and used to update the room temperature. By assigning a dedicated neural network to each interaction type, \gls*{kgnn} models the heat transfer between connected components as a nonlinear function of their temperatures and relevant operating conditions. The physically motivated graph provides structure by specifying which components can exchange heat, while the neural networks allow flexible and nonlinear representations by learning the corresponding heat-transfer relationships.

\subsection{Graph definition}
\begin{figure}[h]
	\centering
	\includegraphics[width=0.5\linewidth]{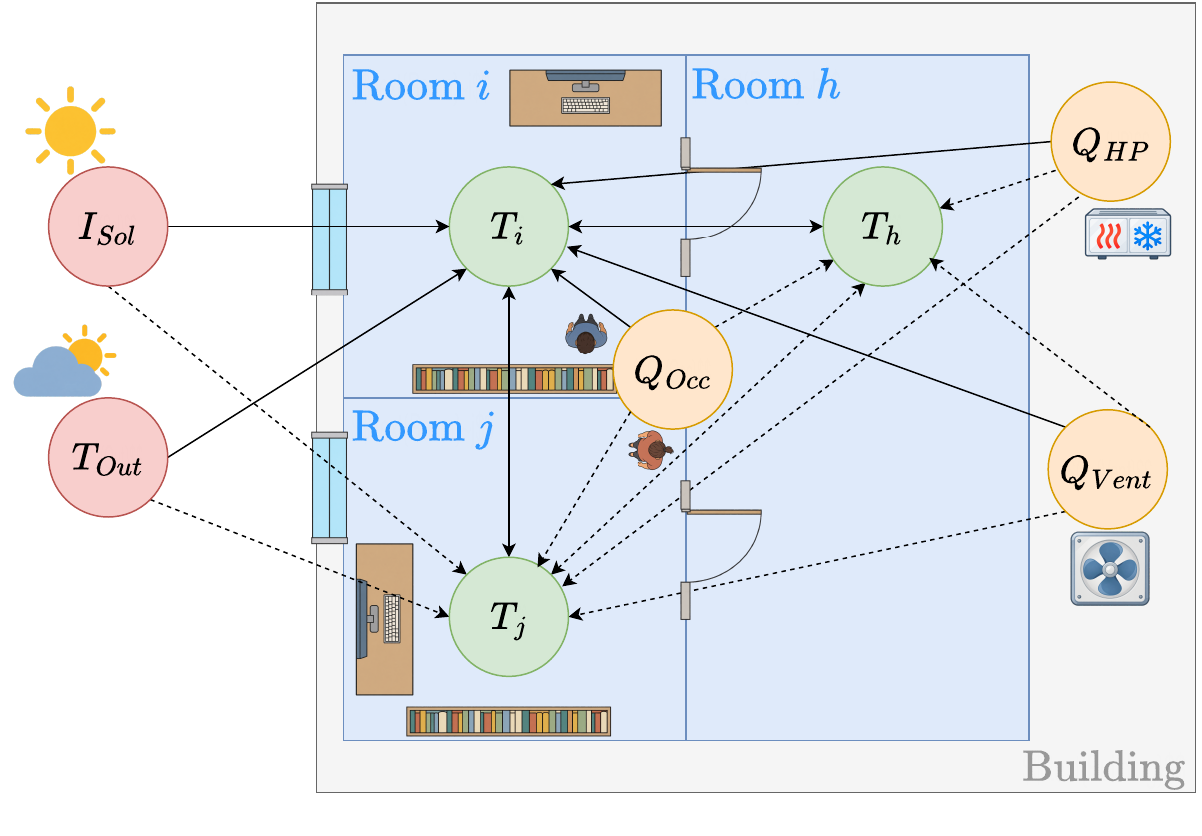}
	\caption{Graph definition of \gls*{kgnn} on the example of a building with three room nodes $T_{i}$, $T_{j}$ and $T_{h}$ (green), outdoor environment $T_{Out}$ and solar radiation node $I_{Sol}$ (red), and heat sources occupancy $Q_{Occ}$, HVAC heating/cooling $Q_{HP}$ as well as HVAC ventilation nodes $Q_{Vent}$ (orange). The directed edges represent the thermal interaction between the nodes.}
	\label{fig:Graph_defintion}
\end{figure}

The graph definition is shown in Figure~\ref{fig:Graph_defintion} and follows a physical topology, where the rooms of a building and heat sources are represented as nodes with physical sensor measurements, and the corresponding heat interactions are defined as edges between the nodes. Every room node has an indoor temperature $T_i^t$ as state at time $t$, while the exogenous heat source nodes are specified as: outdoor environment node with outdoor temperature $T_{Out}^t$, solar radiation node with global solar irradiation $I_{Sol}^t$, heating/cooling heat pump system node with total power $Q_{HP}^t$, ventilation system node with total power $Q_{Vent}^t$, and occupancy node with occupancy schedule $S_{Occ}^t$. 
When two rooms $i$ and $j$ are adjacent, the room–room edge represents the physical connections through which neighboring rooms exchange heat. These room-room edges are defined as bidirectional. For a directed edge $j \to i$, room $j$ is the sender and room $i$ is the receiver. 
The source-room edges are defined as unidirectional. If a room has an exterior wall, an outside interaction edge represents heat exchange between the room and the outdoor environment. A solar interaction edge is defined for any room with at least one window in its walls and represents solar heat gains through its windows. Heating/cooling and ventilation interaction edges are defined for rooms served by the respective systems and represent the associated heat gains or losses. Similarly, an occupancy interaction edge is defined for any room used by occupants and represents heat gains from those occupants. Note that the source nodes are formulated in a centralized way, where one source node per node type connects to all room nodes it interacts with. This is especially useful to efficiently model interactions of a global variable affecting many nodes such as outdoor temperature affecting all rooms with external walls, or to capture interdependencies of a central distribution system with its recipients, like a ventilation system serving several rooms.

\subsection{Model architecture}

\begin{figure}[h]
	\centering
	\includegraphics[width=0.8\linewidth]{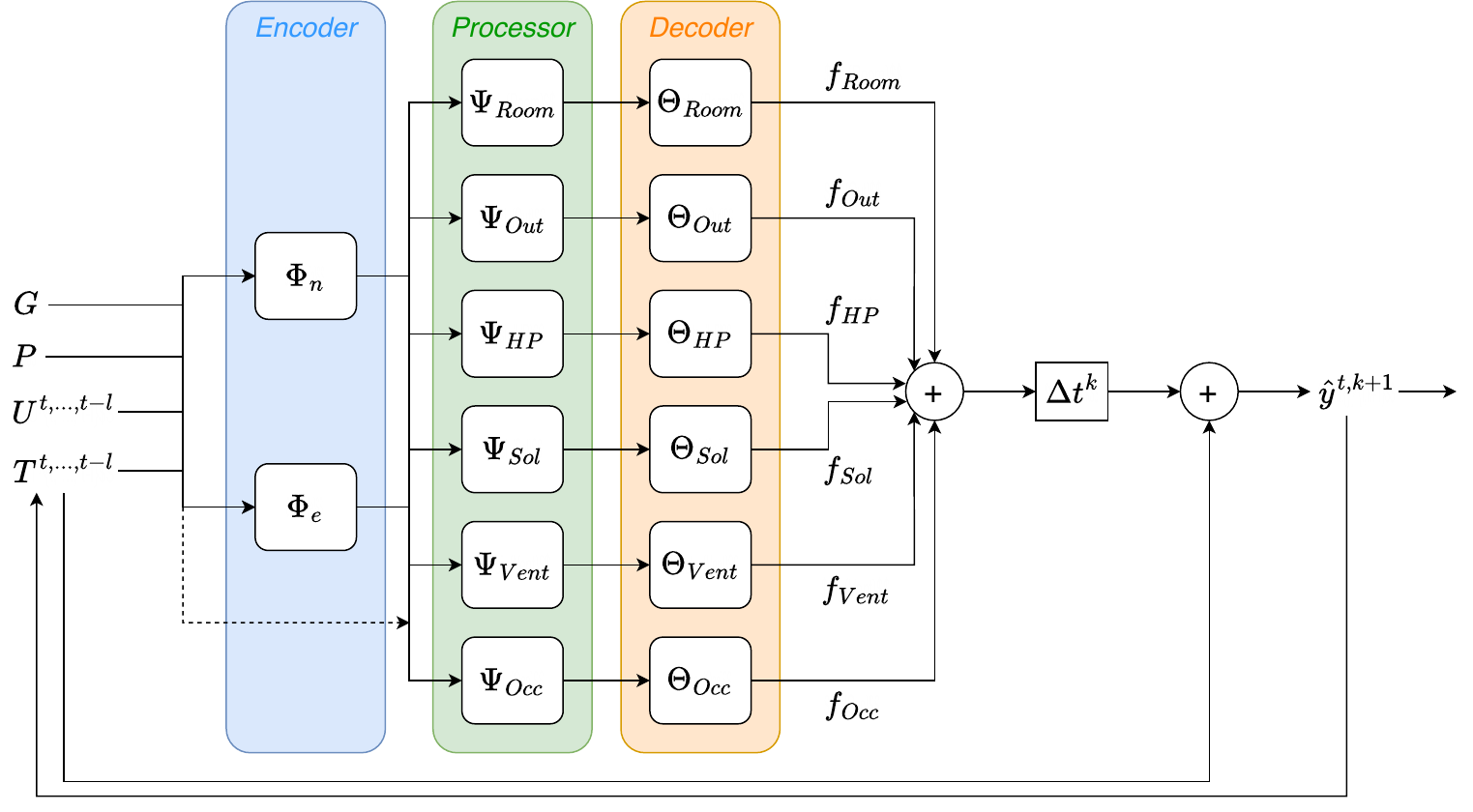}
	\caption{Overview of the recursive \gls*{kgnn} architecture with encoder, processor and decoder for one message passing step $k$. $P$ denotes the set of physical room attributes, $T^{t, ..., t-l}$ the historical indoor temperature measurements and $U^{t, ..., t-l}$ the remaining measurements describing the heat sources. $\Phi_n$ and $\Phi_e$ are node and edge encoder FFNNs, whereas $\Psi_{<\cdot>}^k$ and $\Theta_{<\cdot>}$ are processor and decoder FFNNs according to edge interaction. Further, $\Delta t^k$ indicates the time step increment and $\hat{y}^{k+1}$ the model prediction.}
	\label{fig:KGNN_architecture}
\end{figure}

Overall, the model follows a nonlinear heat balance formulation for a room $i$ in an ordinary differential equation (ODE) form

\begin{equation}
    \frac{\partial T_i(t)}{\partial t} = \sum_{j \in \mathcal{N}_i}
f_{\mathrm{Room},\,j \to i} \bigl(T_j(t), T_i(t), P_{j\to i}\bigr) + \sum_{s \in \mathcal{S}_i} f_{s \to i}
\bigl(u_{s,i}(t), T_i(t), P_{i}\bigr)
\end{equation}

where $f_{Room, j \to i}$ is the heat interaction from room $j$,  $f_{s \to i}$ are heat contributions of the respective source node derived from an encoder-processor-decoder scheme, $P_{i}$ and $P_{j \to i}$ describe physical properties of the room and walls, $\mathcal{N}_i$  is the set of neighboring rooms of room $i$, $\mathcal{S}_i$ the set of external heat sources. The function $f_{Out \to i}$ is the heat exchange with outdoor environment, $f_{Sol \to i}$ the solar gains, $f_{HP \to i}$ the contribution of HVAC heating and cooling, $f_{Vent \to i}$ the contribution of HVAC ventilation, and $f_{Occ \to i}$ the occupancy gains. The detailed model architecture with encoder, processor and decoder is shown in Figure~\ref{fig:KGNN_architecture}. The encoder takes physical properties $P$ of the rooms, temperature sensor readings $T$, exogenous sensors measurements $U$, applies the graph definition $G$ and encodes them into node and edge embeddings. In the processor, these embeddings are then processed together with initial conditions according to the physical interaction type and graph definition. After a decoding per interaction type, the node-aggregation and Euler step is performed. In the following, the individual steps are described in more detail.

\subsubsection{Encoder}
The encoder is the first step in the architecture and constructs node and edge embeddings according to the graph definition $G$, physical properties $P_i$ of each  room $i$, temperature sensor readings $T_i$ and exogenous sensor measurements $U$ from outdoor temperature, solar radiation, heating/cooling, ventilation and occupancy.

\paragraph{Node embedding.}
For each node type, we produce a node embedding $n_i^t$ with an encoder FFNN $\Phi_n$ based on historical node state measurements, node attribute and node type encoding $\tau_{i}^n$. The historical node states provide a finite-memory representation that can implicitly capture thermal inertia effects. As node attribute, we use room volume $V_{i}^{room}$ as a proxy for thermal storage property of the room nodes, while we set it to 0 for the heat source nodes as a placeholder. The node embedding definition is given in Equation~\eqref{eq:embeddings}.
\paragraph{Edge embedding.}
For each edge interaction, we produce an edge embedding $e_{ij}^t$ with an encoder FFNN $\Phi_e$ from a heat-flow proxy representing the thermal driving force, edge attribute and edge type encoding $\tau_{ij}^e$. The heat-flow proxy for room-room interaction is the square of historical temperature difference between sender node and receiver node $(\Delta T_{ij}^t)^2 = (T_i^t - T_j^t)^2$ at times $t, ..., t-l$. The temperature difference is squared to make the edge embedding invariant to the heat-flow direction. Similarly, the temperature difference with the outside temperature $( T_{Out}^t - T_i^t)$, Heat pump heating/cooling supply temperature $\sigma_{v}( T_{HP}^t- T_i^t)$ and ventilation supply temperature $\alpha_{f}(T_{Vent}^t-T_i^t)$ are the heat-flow proxies of corresponding interactions. Moreover, the temperature differences with the heat pump and ventilation supply temperatures are modulated by the regulation-valve opening percentage $\sigma_j$ per room $j$ and the fan speed percentage $\sigma_f$, respectively. In case of solar gains, the proxy is taken as the illuminance factor $b_j^t$ of room $j$ at time $t$, whereas for occupancy gains, the occupant sensible heat gain $p_j^t$ of room $j$ at time $t$ is used.\\
As edge attribute between two rooms or between room and outside environment, we calculate a thermal resistance proxy $\tilde{R}_{ij}$ with the help of wall area $A_{ij}^{wall}$ and wall thickness $d_{ij}^{wall}$. In case of multiple connecting walls, we treat them as parallel heat-flow paths $\tilde{R}_{ij} = (\sum_i A_{ij}^{wall}/d_{ij}^{wall})^{-1}$. For heat pump, ventilation, and occupancy interactions, the edge attribute is given by the room floor area $A_{i}^{room}$, which represents the spatial scale of the zone affected by the interaction. For solar radiation interactions, the edge attribute is instead defined as the total window area $A_{j}^{window}$, reflecting the aperture through which solar gains enter the zone. The edge embedding is defined in Equation~\eqref{eq:embeddings}.

\begin{equation}
\begin{aligned}[t]
{n}_i^t &=
\begin{cases}
\Phi_n\left(
    T_i^{t,\ldots,t-l},
    V_i^{\mathrm{room}},
    \tau^{n}_i
\right) \\
\Phi_n\left(
    T_{\mathrm{Out}}^{t,\ldots,t-l},
    0,
    \tau^{n}_i
\right) \\
\Phi_n\left(
    Q_{\mathrm{HP}}^{t,\ldots,t-l},
    0,
    \tau^{n}_i
\right) \\
\Phi_n\left(
    I_{\mathrm{Sol}}^{t,\ldots,t-l},
    0,
    \tau^{n}_i
\right) \\
\Phi_n\left(
    Q_{\mathrm{Vent}}^{t,\ldots,t-l},
    0,
    \tau^{n}_i
\right) \\
\Phi_n\left(
    S_{\mathrm{Occ}}^{t,\ldots,t-l},
    0,
    \tau^{n}_i
\right)
\end{cases}
\end{aligned}
\begin{aligned}[t]
{e}_{ij}^t &=
\begin{cases}
\Phi_e\left(
    (\Delta T_{ij}^{t,\ldots,t-l})^2,
   \tilde{R}_{ij},
    \tau^{e}_{ij}
\right) \\
\Phi_e\left(
    \Delta T_{ij}^{t,\ldots,t-l},
    \tilde{R}_{ij},
    \tau^{e}_{ij}
\right) \\
\Phi_e\left(
    \sigma_{j}\Delta T_{ij}^{t,\ldots,t-l},
    A_{j}^{\mathrm{room}},
    \tau^{e}_{ij}
\right) \\
\Phi_e\left(
    b_j^{t,\ldots,t-l},
    A_{j}^{\mathrm{window}},
    \tau^{e}_{ij}
\right) \\
\Phi_e\left(
    \alpha_{f}\Delta T_{ij}^{t,\ldots,t-l},
    A_{j}^{\mathrm{room}},
    \tau^{e}_{ij}
\right) \\
\Phi_e\left(
    p_{j}^{t,\ldots,t-l},
    A_{j}^{\mathrm{room}},
    \tau^{e}_{ij}
\right)
\end{cases}
\end{aligned}
\label{eq:embeddings}
\end{equation}

\subsubsection{Processor}
The processor module defines the recursive message passing that produces messages $m_{ij}^k$ defined in Equation~\eqref{eq:procdec}. For each edge interaction type room-room exchange, room-outdoor exchange, HVAC heating/cooling, HVAC ventilation, solar gains, and occupancy gains, we use a separate processing FFNN denoted as $\Psi_{<\cdot>}^k$. Each message passing round $k$ performs a learned time substep of step size $\Delta t^k = \Delta t / K$. Across \(K\) rounds, these repeated state updates allow information to propagate up to \(K\) hops. Note that the node and edge embeddings are initialized using the initial condition $T_i^{k=0} := T_i^t$ and are recomputed at each subsequent messsage passing step in an autoregressive manner. The values of the heat sources are propagated forward during message passing under the assumption of perfect forecast.

\subsubsection{Decoder}
After the message passing, we employ a separate decoding FFNN $\Theta_{<\cdot>}$ for each edge interaction type to map back the messages into a heat contribution $q_{ij}^k$. The processor and decoder equation are defined in Equation \eqref{eq:procdec}.

\begin{equation}
\begin{aligned}[t]
m_{ij}^{k} &=
\begin{cases}
\Psi_{\mathrm{Room}}^k\left(
    {n}_{i}^{k},
    {n}_{j}^{k},
    {e}_{ij}^{k},
    T_i^{k},
    T_j^{k}
\right) \\
\Psi_{\mathrm{Out}}^k\left(
    {n}_{i}^{k},
    {n}_{j}^{k},
    {e}_{ij}^{k},
    T_{\mathrm{Out}}^{t},
    T_i^{k}
\right) \\
\Psi_{\mathrm{HP}}^k\left(
    {n}_{i}^{k},
    {n}_{j}^{k},
    {e}_{ij}^{k},
    Q_{\mathrm{HP}}^{t},
    T_i^{k}
\right) \\
\Psi_{\mathrm{Sol}}^k\left(
    {n}_{i}^{k},
    {n}_{j}^{k},
    {e}_{ij}^{k},
    I_{\mathrm{Sol}}^{t},
    T_i^{k}
\right) \\
\Psi_{\mathrm{Vent}}^k\left(
    {n}_{i}^{k},
    {n}_{j}^{k},
    {e}_{ij}^{k},
    Q_{\mathrm{Vent}}^{t},
    T_i^{k}
\right) \\
\Psi_{\mathrm{Occ}}^k\left(
    {n}_{i}^{k},
    {n}_{j}^{k},
    {e}_{ij}^{k},
    S_{\mathrm{Occ}}^{t},
    T_i^{k}
\right)
\end{cases}
\end{aligned}
\qquad
\begin{aligned}[t]
q_{ij}^{k} &=
\begin{cases}
\Theta_{\mathrm{Room}}\left(m_{ij}^{k}\right) \vphantom{\displaystyle \Psi}\\
\Theta_{\mathrm{Out}}\left(m_{\mathrm{Out}\to i}^{k}\right) \vphantom{\displaystyle \Psi_{\mathrm{Occ}}\left(
    {n}_{i}^{k},
    {n}_{j}^{k},
    {e}_{ij}^{k},
    Q_{\mathrm{Vent}}^{t},
    T_i^{k}
\right)}\\
\Theta_{\mathrm{HP}}\left(m_{\mathrm{HP}\to i}^{k}\right) \vphantom{\displaystyle \Psi_{\mathrm{Occ}}\left(
    {n}_{i}^{k},
    {n}_{j}^{k},
    {e}_{ij}^{k},
    Q_{\mathrm{Vent}}^{t},
    T_i^{k}
\right)}\\
\Theta_{\mathrm{Sol}}\left(m_{\mathrm{Sol}\to i}^{k}\right) \vphantom{\displaystyle \Psi_{\mathrm{Occ}}\left(
    {n}_{i}^{k},
    {n}_{j}^{k},
    {e}_{ij}^{k},
    Q_{\mathrm{Vent}}^{t},
    T_i^{k}
\right)}\\
\Theta_{\mathrm{Vent}}\left(m_{\mathrm{Vent}\to i}^{k}\right) \vphantom{\displaystyle \Psi_{\mathrm{Occ}}\left(
    {n}_{i}^{k},
    {n}_{j}^{k},
    {e}_{ij}^{k},
    Q_{\mathrm{Vent}}^{t},
    T_i^{k}
\right)}\\
\Theta_{\mathrm{Occ}}\left(m_{\mathrm{Occ}\to i}^{k}\right) \vphantom{\displaystyle \Psi_{\mathrm{Occ}}\left(
    {n}_{i}^{k},
    {n}_{j}^{k},
    {e}_{ij}^{k},
    Q_{\mathrm{Vent}}^{t},
    T_i^{k}
\right)}\\
\end{cases}
\end{aligned}
\label{eq:procdec}
\end{equation}

\subsubsection{Update}
The forecast update at each step $k$ is an explicit forward Euler step with step size $\Delta t^k$. The node messages are aggregated according to the graph definition $G$, leading to the update 

\begin{equation}
    \widehat{T}_i^{t,k+1}
    = \widehat{T}_i^{t,k} + \Delta t^k \sum_j q_{ij}^{t,k},
    \qquad \widehat{T}_i^{t,0} = T_i^t, \qquad k = 0,\ldots,K-1
\end{equation}

Thus, the final forecast $\widehat{T}_i^{t+1}$ entails several recursive substepping updates

\begin{equation}
    \widehat{T}_i^{t+1} = \sum_{k=0}^{K-1} \widehat{T}_i^{t,k} + \Delta t^k \sum_j  q_{ij}^{t,k}
\end{equation}

\section{Case study}
In this section, we outline the data set, graph construction, model implementation details, baselines, training objective and evaluation metrics.

\subsection{Dataset}
\label{sec:dataset}

\begin{figure}[h]
	\centering
	\includegraphics[width=0.65\linewidth]{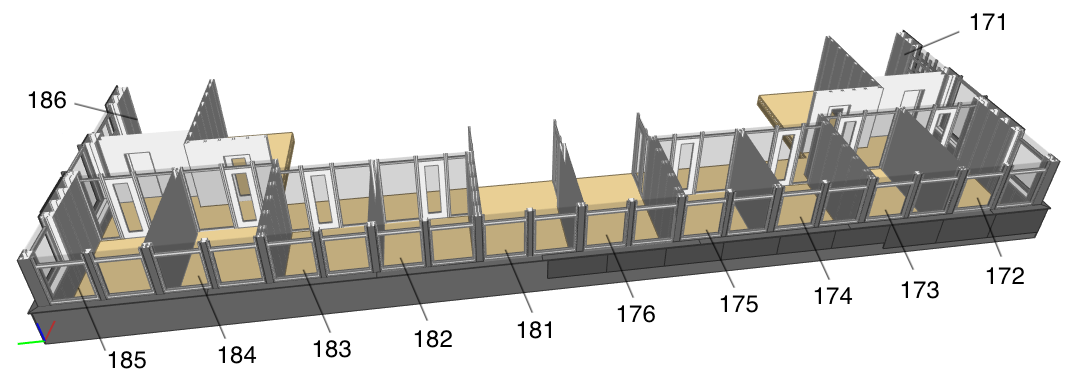}
	\caption{Sprint unit at Empa with 12 offices, 2 hallways and 2 utility rooms facing inwards.}
	\label{fig:sprint_layout}
\end{figure}

The main subject of investigation is the Sprint office unit \cite{kakkos_paving_2022}, located in the NEST building at the Swiss Federal Laboratories for Materials Science and Technology (Empa) in Dübendorf \cite{richner_nest_2018}, as shown in Figure~\ref{fig:sprint_layout}. 
The unit comprises 12 office rooms, 2 corridors and 2 utility rooms and is constructed primarily from reused materials, in line with circular construction principles. The offices are equipped with various indoor and outdoor sensors recording data over several years at a 1-minute resolution, including indoor room temperature, outdoor dry-bulb temperature, global solar radiation, light illuminance per room, motion detector signal per room, heating/cooling thermal power, heating/cooling supply temperature, regulation valve opening per room, ventilation thermal power, ventilation supply temperature and fan speed percentage. A comprehensive overview of all weather, building, and room sensors utilized in this study is provided in Table~\ref{table:features}. Our study concentrates on the 12 office rooms as thermal zones, merging the corridor with the outer most room to a single zone because the corridor does not have sensors installed. The utility rooms are excluded from our study because they are neither used as offices nor equipped with sensors. The considered offices have a total area of 156 $m^2$. Each office has a floor area between 8-14 $m^2$, 2 or 3 windows, an office desk for one worker, and a cupboard. The partition walls between office rooms are made of carpet, books and roof tiles, while the partition between office rooms and corridor is constructed out of wood and glass.
The HVAC system has both a hydronic heating/cooling system as well as an air-based mechanical ventilation system and serves all 12 office rooms. In addition to supplying fresh air, the air-based system incorporates a duct-mounted heating/cooling coil that can provide supplementary heating /cooling.\\
The physical properties of each room for floor area, room volume, wall area, wall thickness, window area are taken from the building documentation. We choose the dataset for our case study to span two years from February 2022 to January 2024. 
Among the sensor variables for graph construction, room illuminance and occupancy schedule are derived signals. The room illuminance is normalized over the span of the dataset to calculate the light illuminance factor in percentage. The occupancy schedule is a binary indicator representing an assumed office-hours pattern, set to 1 between 08:00 and 17:00 and to 0 otherwise. The motion detector signal is multiplied by an assumed person heat gain of 70 W to get the occupant sensible heat gain.
Further, we use a filtering mask to discard all time windows that contain a missing sequence longer than 4 steps (1 hour). The percentage of missing values is around 1.8\% for the entire dataset. The remaining missing values are linearly interpolated and the dataset is aggregated to 15-minutes resolution. \\
In order to investigate under which conditions incorporating physical knowledge as an architectural inductive bias is particularly beneficial, we evaluate how the different models generalize under different levels of training data availability and exposure to operating conditions. To this end, we design three distinct main experiments. The first one is the low data availability experiment, where we use March 2022 as data basis to demonstrate a common low data scenario while keeping seasonal variability minimal. Moreover, we employ a chronological 80/20\% train-test split, where 20\% of the training data is utilized as validation set.
The second one is the cross-operation generalization experiment, where we train on September 2022 and test on October 2022 in order to evaluate the ability of the model to generalize between different building operation regimes. We choose these two months because of their temporal proximity, while still exhibiting distinct operating conditions: September includes both heating and cooling operation, whereas October is characterized by heating only.
The third one is the high data availability experiment where we train on one year from February 2022 to January 2023 and test on the remaining year from February 2023 to January 2024, representing an ideal practical scenario in which a full annual cycle of measurements is available for training, allowing the models to learn from seasonal variations in weather and HVAC operation before being evaluated on a separate annual cycle.. An exemplary feature subset of a room on the outer right end is shown in the Appendix in Figure~\ref{fig:sensor_plot_march} with outdoor temperature, indoor temperature, solar radiation, illuminance factor, room-specific heating/cooling thermal power, heating/cooling supply temperature, room-disaggregated ventilation thermal power, ventilation supply temperature, ventilation volume factor and occupancy heat gain.
For all experiments, we employ a chronological 80/20\% train-test split, where 20\% of the training data is utilized as validation set.

\begin{table}[t]
    \caption{All sensor measurements grouped by node type}
    \begin{tabular}{@{}ll@{}}
    \toprule
    Node type            & Sensor measurements                                                                                     \\ \midrule
    Room                 & Indoor temperature per room $[^\circ C]$                                                             \\
Outdoor              & Dry-bulb temperature $[^\circ C] $                                                                    \\
    Solar                & Global solar irradiation $[W/m^2]$, light illuminance $[lux]$                                           \\
    HVAC heating/cooling & Thermal power $[W]$, supply temperature $[^\circ C]$, regulation valve opening per room $[\%]$ \\
    HVAC ventilation     & Thermal power $[W]$, supply temperature $[^\circ C]$, fan speed percentage $[\%]$                         \\
    Occupancy            & Motion detector signal per room $[0/1]$, schedule $[0/1]$                                                   \\ \bottomrule
    \end{tabular}
    \label{table:features}
\end{table}

\subsection{Experimental setup}
For the experiments, we utilize a historical window of 4 hours (16 steps), informed by an autocorrelation analysis of the indoor temperature time series (see Figure~\ref{fig:pacf_plot} in Appendix. We evaluate multi-step forecasting over a prediction horizon of 6 hours (24 steps), following prior work on room-level temperature prediction \cite{wang_scalable_2026, vasisht_physics_2026, xiao_building_2023, taboga_neural_2024}. Further, the evaluation proceeds in a sliding window manner with stride 1.
The filtering mask from the preprocessing step is used to discard all time windows that contain a missing sequence longer than 1 hour (4 steps). During training, we optimize the mean squared error across the 12 rooms and samples as training objective. We decide for a one-step loss since we observe higher errors for a multi-step loss (see Table \ref{tab:one_step_training} and \ref{tab:multi_step_training} in Appendix).
The forecasts are generated autoregressively over the whole prediction horizon with the values of the heat sources carried forward during message passing under the perfect forecast assumption. For all compared models, training is performed with a batch size of 32 and early stopping with a patience of 20, minimum delta of 1e-4, maximum epochs of 1’000, as well as validation split of 20\% . The learning optimizer is Adam with a starting learning rate of 1e-3 and gradient clipping at 1. All main experiments are repeated for the three random seeds. All models are implemented in Pytorch \cite{pytorch} based on Pytorch Lightning \cite{pytorch_lightning}, Pytorch Geometric \cite{pytorch_geometric} and Pytorch Spatiotemporal \cite{pytorch_spatiotemporal}. 
For each experiment, we use a common hyperparameter optimization protocol across neural baseline models, selecting the number of hidden layers and hidden neurons units by grid search on the validation set using the search space \{1,2,3\} for layers and \{64, 128, 256, 512\} for neurons. Architecture-specific hyperparameters were taken from the original publication.
For all neural models, we standardize input and target variables by sensor category. We fit a single scaler to the target indoor temperatures and apply it to indoor, outdoor, and HVAC supply temperatures. This places all temperature measurements on a common scale and preserves the sign of temperature differences computed from the scaled values. We also fit one shared scaler within each of the following categories: thermal power signals, occupancy signals, illuminance factors, and valve positions. Each remaining signal is standardized separately.

\subsection{Model architecture and baselines}
We evaluate KGNN against a range of baselines, including graph-based models and established forecasting methods.
We consider the physics-constrained graph model (PCGNN) for multi-zone indoor temperature prediction \cite{yang_physics-constrained_2024} as baseline due to its physics-constrained, autoregressive formulation and previous application to real-world office building dataset.
Further, we compare against the Physically consistent Neural Network (PCNN) \cite{di_natale_physically_2022, di_natale_towards_2023} as a physics-constrained baseline for room-temperature prediction, allowing us to assess the benefit of learned graph-based interaction modeling.
We also take the resistance-capacitance model (RC) as a linear baseline to evaluate the extent to which nonlinear dynamics improve predictive performance.
To examine the degree to which physics-constrained dynamics influence predictive performance, we benchmark against a LSTM-GCN spatio-temporal graph neural network.
To evaluate the benefit of explicitly parameterizing the temperature evolution as a time-stepped graph dynamical system, we include the two baselines FFNN and LSTM \cite{hochreiter_long_1997}.
Since indoor temperatures typically evolve slowly, the persistence model (PER) constitutes a competitive naive baseline. Its inclusion ensures that improvements can be attributed to learned dynamics rather than simply exploiting thermal inertia. 
The model specific implementations of \gls*{kgnn} and chosen baselines are described in the following.

\subsubsection{\acrlong*{kgnn} (\gls*{kgnn})}
In our proposed \gls*{kgnn}, we employ a encoder-processor-decoder architecture. The node and edge encoders, the processor modules per thermal interaction, as well as the decoder modules per thermal interaction are chosen to have one hidden layer, each with 128 neurons and ReLU activation. Based on our experimental observations, this architecture provides sufficient expressiveness for capturing the local nonlinear mappings with limited computational complexity. The number of message passing steps is chosen to be two, providing a balance between capturing direct and indirect thermal interactions while limiting excessive information mixing. Additional message passing rounds did not improve performance in our experimental observations. The node and edge type encoding is chosen as ordinal categorical encoding.

\subsubsection{Physics-constrained Graph Net (PCGNN)}

The Physics-Constrained Graph Neural Network (PCGNN) \cite{yang_physics-constrained_2024} embeds a RC-inspired thermal equations into a graph neural network to capture inter-zone heat exchange and zone-level thermal dynamics, while learning unknown physical parameters from operational data subject to physical constraints imposed through the loss function. Its graph definition uses thermal zones as nodes and heat-transfer paths between zones as edges. 
Inter-zone messages are parameterized as RC-inspired heat-transfer with edge interaction function $f_e$. A node embedding FFNN $f_q$ then combines the aggregated heat-flow information $h_i^t$ from neighboring zones $\mathcal{N}(i)$ together with local features $X_i^t$ into embedding $q_i^{t}$. An additional FFNN $f_s$ combines HVAC, ambient, and neighboring-zone contributions into an equivalent thermal forcing $T_{is}$, whereas a FFNN $f_0$ learns the initial condition term $T_{i0}$ from historical values. The final temperature prediction $\hat{y}_i^{t+1}$ is obtained by using the first-order response of an RC model with time constant $\tau_i=R_iC_i$. The model is formulated as\footnote{In the original paper, the authors write the continuous closed-form solution in their equation (5) as $T_{ns} + (T_{n0}^t-T_{s}^t)e^{-t/\tau}$. The third term does not match the first order RC analytical solution and is hence modified accordingly in the discretized equation.}

\begin{equation}
\begin{aligned}
        T_{is}^t =& f_s( q_i^t ), \qquad q_i^t = f_q \big( h_i^t, X_i^t \big), \qquad h_i^t = \big| \sum_{j \in \mathcal{N}_i}  f_e(T_i^t, T_j^t) \big| \\
        \widehat{T}_i^{t+1} =& T_{is} + (T_{i0}^t-T_{is}^t)e^{-\Delta t/\tau_i}, \quad         T_{i0} = f_0(T_i^{t,...,t-l})\\
\end{aligned}
\end{equation}

where $T_i$ denotes the room temperature of room $i$ and $\mathcal{N}_i$ is the set of neighboring rooms.
Besides the common mean squared error loss prediction loss, the original formulation is trained with a physics-inspired ranking penalty $\ell_{rank}$ to encourage the learned thermal time constants $\tau_n$ to follow the physically expected ordering implied by zone size with $\ell_{rank} = \sum_i \max(0, -\tau_i + \tau_{n+1})$. \\
In PCGNN, we implement the edge interaction function as $\Delta T_{ij}^t / R_{ij}$, ensure $R_{ij} > 0$ with a softplus function, and employ a min-max input normalization, and regard only the heat sources outdoor environment as well as HVAC heating/cooling in accordance to the original implementation. 

To ensure a fairer and more controlled comparison, we additionally formulate an adapted version PCGNN*, where heat sources not considered in the original implementation (solar radiation and occupancy) are added to the equivalent heat source transformation, the node and edge attributes are included and the standard scaling per category is applied. Further, we also employ standard scaling per sensor category in PCGNN*.

Since PCGNN is also a physics-informed graph neural network approach, we  constrast the main differences of PCGNN and KGNN in graph construction, thermal interaction formulation and integration of physical knowledge, to clearly distinguish their modeling approach in the following.
PCGNN represents the building as a homogeneous, undirected graph, in which nodes correspond exclusively to thermal zones and edges represent inter-zone heat exchange. HVAC operation is incorporated through zone-specific inputs rather than explicitly represented as a shared system, while solar radiation and occupancy are not considered. In contrast, the KGNN employs a heterogeneous graph with directed and bidirectional edges, explicitly representing all considered thermal interactions including a shared HVAC system, solar radiation and occupancy. While the PCGNN prescribes RC-inspired heat-transfer equations with learnable resistance/capacitance parameters, the KGNN incorporates physical room properties as graph attributes and employs interaction-specific learnable functions. Furthermore, the PCGNN encourages physical consistency through additional penalty terms in the loss function, whereas the KGNN relies on architectural inductive biases without imposing soft physical constraints

\subsubsection{Physically consistent Neural Network (PCNN)}
The Physically Consistent Neural Network (PCNN) \cite{di_natale_physically_2022, di_natale_towards_2023} combines a physics-inspired linear module governing heat exchange and HVAC contributions with a parallel neural network capturing unresolved thermal dynamics, ensuring physical consistency with respect to HVAC inputs, outdoor temperatures, and neighboring zone temperatures by design.
The model decomposes the predicted indoor temperature into two recursively evolving components: a nonlinear unforced dynamics state $D$ processing solar radiation and occupancy gains and a physics-inspired energy accumulator $E$ based on a lumped RC model formulation.
The predicted temperature $\widehat{T}_i$ is

\begin{equation}
\begin{aligned}
    D_i^{t+1} =& D_i^t + f_D(D_i^t, B_i^t)\\
    E_i^{t+1} =& E_i^{t} + \Delta t \big( g_i(u_i^t) + b_i(T_{Out}^t - T_i^t) + \sum_{j \in \mathcal{N}_i} c_{ij}(T_{j}^t - T_i^t)\big) , \qquad 
    g_i(u) = \begin{cases}
        a_iu, \text{if heating}\\
        d_iu, \text{if cooling}
    \end{cases} \\
    \widehat{T}_i^{t+1} =& D_i^{t+1} + E_i^{t+1}, \quad     a_i>0, \qquad b_i>0, \qquad c_{ij}>0, \qquad b_i + \sum_{j\in \mathcal{N}(i)} c_{ij} < \tfrac{1}{\Delta t}
\end{aligned}
\end{equation}

where $f_{D}$ is a encoder-LMST-decoder network capturing nonlinear dynamics not explicitly represented by the physical model, $u$ is the heating/cooling input, $B_i^t$ are inputs not taken into account in $E$ such as solar radiation, $\mathcal{N}_i$ is the neighborhood of node $n$, and $a$, $b$, $c$ and $d$ are trainable coefficients controlling the effects of heating and thermal exchange. To ensure monotonicity with respect to inputs, the positivity conditions are enforced on the coefficients.\\
Regarding PCNN, we implement the variant S-PCNN and employ a min-max input normalization in accordance to the original implementation. To adjust PCNN to the studied building system, we added ventilation term to the heat balance equation. For the HVAC heating/cooling and HVAC ventilation heat gain, the original power-based formulation is used. Timestamp features is disregarded to maintain a physically grounded comparison with all models. The positivity of coefficients is ensured with an exponential formulation according to the original implementation. The whole historical window is taken as warm start for the model. We also provide an adapted version PCNN*, where the node and edge attributes are integrated, the temperature-based formulation is used for HVAC heat gains, and the standard scaling per category is applied. In addition, we apply standard scaling per sensor category in PCNN*.

\subsubsection{Resistance-Capacitance model (RC)}
The resistance-capacitance (RC) model represents building thermal dynamics through a lumped-parameter thermal network, in which thermal resistances govern heat exchange and thermal capacitances describe heat storage, with unknown physical parameters estimated from operational data. In our system formulation, the equation reads
\begin{equation}
\begin{aligned}
    \widehat{T}_i^{t+1} =& T_i^{t} + \tfrac{\Delta t}{C_i}\big(\tfrac{1}{R_{Out}}(T_{Out}^t - T_i^t) + \tfrac{\sigma_i}{R_{HP}}(T_{HP}^t - T_i^t) + \tfrac{\alpha_f}{R_{Vent}}(T_{Vent}^t - T_i^t) + \gamma_i I_{Sol} + \beta_i p_i + \sum_{j \in \mathcal{N}(i)} \tfrac{1}{R_{ij}}(T_{j}^t - T_i^t)\big) 
\end{aligned}
\end{equation}

where $C_i > 0$ are the room capacitances, $R_{ij} > 0$ the thermal resistances between rooms, $R_{HP} > 0$ the equivalent heat pump resistance, $R_{Vent} > 0$ the equivalent ventilation resistance, $\gamma_i \ge 0$ the solar coefficient and $\beta_i \ge 0$ the occupancy coefficient. \\
For the RC model, the node and edge attributes are integrated as constant multiplier for the coefficients. The solar illuminance feature is not included due to the solar heat gain formulation with global solar irradiation, and the temperature-based formulation for HVAC heat gains is used. The positivity of coefficients is ensured with a softplus function to preserve smooth differentiability and stable gradient-based optimization.

\subsubsection{Spatio-temporal Graph Neural Networks}
The LSTM-GCN \cite{kipf_semi-supervised_2017} is a widely used spatio-temporal graph neural network, which encodes temporal evolution of each node with an LSTM and then propagates the resulting representations across the graph with GCN layers to capture spatial dependencies. The model prediction is calculated as

\begin{equation}
    \begin{aligned}
        \mathbf{H}^t =& [\mathbf{h}_{1}^t, ..., \mathbf{h}_{N}^t]^T, \quad \mathbf{h}_{i}^t = \mathrm{LSTM}(\mathbf{X}_i^t), \quad \tilde{\mathbf{A}}= \mathbf{A} + \mathbf{I}, \quad \tilde{\mathbf{D}}= \sum_j \mathbf{A}_{ij}  \\
        \widehat{\mathbf{T}}^{t+1} =& f_{out}(\mathbf{H}^{k+1}), \quad         \mathbf{H}^{k+1} = \sigma(\tilde{\mathbf{D}}^{-1/2}\tilde{\mathbf{A}}\tilde{\mathbf{D}}^{-1/2}\mathbf{H}^{k}\mathbf{W}^{k})
    \end{aligned}
\end{equation}

where $\mathbf{A}$ is adjacency matrix, $N$ number of nodes, $\sigma$ activation function, $k$ number of GCN layers and $f_{out}$ a FFNN.\\
In case of LSTM-GCN, we apply the standard scaling per sensor category. The number of message passing steps is chosen to be 2, for the same reason as in \gls*{kgnn}.

\subsubsection{Standard Neural Networks}
The two models FFNN and LSTM are established baselines for forecasting. In our formulation, they predict the next temperature directly as

\begin{equation}
    \widehat{\mathbf{T}}^{t+1} = f_{direct}(\mathbf{X}^t)
\end{equation}

where $f_{direct}$ is the Neural Network, $X^t$ contains all node features, and $\hat{\mathbf{y}}_t$ are the predictions for nodes.\\
For both FFNN and LSTM we apply the standard scaling per sensor category.

\subsubsection{Persistence (PER)}
The persistence model (PER) is a widely employed and simple baseline, where the last observed value is carried forward throughout the prediction horizon. It is calculated as

\begin{equation}
    \widehat{T}_i^{t+1} = T_i^t
\end{equation}

\subsection{Evaluation metrics}
In this section, we present the forecasting metrics for predictive accuracy, spatiotemporal consistency and physical response consistency.

\subsubsection{Predictive accuracy}
In order to evaluate the forecasting accuracy, we employ the Mean Absolute Error (MAE) due to its insensitivity to outliers, and Root Mean Squared Error (RMSE) due to the outlier penalization. The horizon-step and overall forecasting metrics are defined in the following:

\begin{equation}
\begin{alignedat}{2}
\mathrm{MAE}_h
&= \frac{1}{RN}\sum_{r=1}^R \sum_{i=1}^N
    \left|y_i^{r,h}-\hat{y}_i^{r,h}\right|,
&\qquad
\mathrm{MAE}
&= \frac{1}{RHN}\sum_{r=1}^R\sum_{h=1}^H\sum_{i=1}^N
    \left|y_i^{r,h}-\hat{y}_i^{r,h}\right|
\\[0.5em]
\mathrm{RMSE}_h
&= \sqrt{\frac{1}{RN}\sum_{r=1}^R\sum_{i=1}^N
    \left(y_i^{r,h}-\hat{y}_i^{r,h}\right)^2},
&\qquad
\mathrm{RMSE}
&= \sqrt{\frac{1}{RHN}\sum_{r=1}^R\sum_{h=1}^H\sum_{i=1}^N
    \left(y_i^{r,h}-\hat{y}_i^{r,h}\right)^2}
\end{alignedat}
\end{equation}

where $y_i^{r,h}$ and $\hat{y}_i^{r,h}$ represent the real and predicted room temperatures of room node $i$ at time $t=h$ in rollout sample $r$. The metrics are calculated across $R$ rollout samples, $H$ horizon time steps and $N$ room nodes.

\subsubsection{Spatiotemporal consistency}
Standard prediction errors measure pointwise deviations in room temperatures, but they do not indicate whether the model predicts physically consistent temperature differences between connected zones. To assess whether a model preserves the spatial thermal structure of the building, we introduce a thresholded Temperature-Gradient Violation Rate (TGVR) defined as

\begin{equation}
    \text{TGVR} = \dfrac{\sum_{r=1}^{R} \sum_{h=1}^{H} \sum_{(i,j) \in \mathcal{E}} \mathbb{1}{\left\{|y_i^{r,h} - y_j^{r,h}| \ge \tau \right\}}\mathbb{1}{\left\{ (\hat{y}_i^{r,h} - \hat{y}_j^{r,h})(y_i^{r,h} - y_j^{r,h}) < 0 \right\}}}{\sum_{r=1}^{R} \sum_{h=1}^{H} \sum_{(i,j) \in \mathcal{E}} \mathbb{1}{\left\{|y_i^{r,h} - y_j^{r,h}| \ge \tau \right\}}}
\end{equation}

where $\mathbb{1}\{\cdot\}$ is the indicator function, $|\mathcal{E}|$ is the number of edges in the graph, $\tau$ is the threshold, $S$ is the total number of rollout samples and $H$ is the number of horizon steps. The role of the threshold $\tau$ is to cut-off gradients below the effective temperature measurement resolution that are not physically identifiable from the measurement. A lower value indicates better preservation of the building’s spatial thermal structure, indicating that the model predicts the warmer side of an edge correctly more often. We compute TGVR with a temperature gradients with threshold of $\tau = 0.5$, so that sign violations are evaluated only when the measured temperature difference exceeds the sensor quantization\\
To assess the agreement in trajectory shape between predicted and observed indoor temperatures, we employ the Pearson correlation coefficient, defined as

\begin{equation}
\begin{aligned}
    \mathrm{Pearson} =& \frac{
\sum_{r=1}^{R}\sum_{h=1}^{H}\sum_{i=1}^{N}
\left(y_i^{r,h} - \mu_{y}\right)
\left(\hat{y}_i^{r,h} - \mu_{\hat{y}}\right)
}{\sqrt{\sum_{r=1}^{R}\sum_{h=1}^{H}\sum_{i=1}^{N}
\left(y_i^{r,h} - \mu_{y}\right)^2}
\sqrt{\sum_{r=1}^{R}\sum_{h=1}^{H}\sum_{i=1}^{N}
\left(\hat{y}_i^{r,h} - \mu_{\hat{y}}\right)^2}} \\
\mu_{y} =& \frac{1}{RHN}
\sum_{r=1}^{R}\sum_{h=1}^{H}\sum_{i=1}^{N}
y_i^{r,h}, \qquad \mu_{\hat{y}} = \frac{1}{RHN} \sum_{r=1}^{R}\sum_{h=1}^{H}\sum_{i=1}^{N} \hat{y}_i^{r,h}
\end{aligned}
\end{equation}

Complementary, to evaluate whether the forecast reproduces the relative amplitude of temperature variability, we calculate the ratio between the coefficient of variation of the predicted values and the coefficient of variation of true values (CVR) as

\begin{equation}
    \mathrm{CVR} = \dfrac{\sigma_{\hat{y}}\mu_{y}}{\sigma_{y}\mu_{\hat{y}}}, \qquad
    \sigma_y = \sqrt{\frac{1} {RHN}\sum_{r=1}^{R}\sum_{h=1}^{H}\sum_{i=1}^{N}\left(y_i^{r,h} - \mu_{y}\right)^2}, \qquad \sigma_{\hat{y}} = \sqrt{\frac{1}{RHN}\sum_{r=1}^{R}\sum_{h=1}^{H}\sum_{i=1}^{N}\left(\hat{y}_i^{r,h} - \mu_{\hat{y}}\right)^2}
\end{equation}

\subsubsection{Physical response consistency}
As a Jacobian monotonicity score, we evaluate the percentage of samples where the partial derivatives of the model output with respect to the input satisfies the expected physical sign.The Jacobian monotonicity for an exogenous heat source signal $\text{JM}_u$ and adjacent room temperatures $\text{JM}_{adj}$ are defined as \cite{vasisht_physics_2026} 

\begin{equation}
    \text{JM}_u = \dfrac{1}{RN} \sum_{r=1}^R \sum_{i=1}^N \mathbb{1} \left\{ {\dfrac{\partial \hat{y}_i^{r,h=1}}{\partial u_i^{r,h=0}} > 0} \right\}, \qquad
    \text{JM}_{adj} = \dfrac{1}{RN} \sum_{r=1}^R \sum_{i=1}^N \dfrac{1}{|\mathcal{N}(i)|}\sum_{j \in \mathcal{N}(i)}\mathbb{1} \left\{ {\dfrac{\partial \hat{y}_i^{r,h=1}}{\partial y_j^{r,h=0}} > 0} \right\}
\end{equation}

where $|\mathcal{N}(i)|$ denotes the cardinality of the neighborhood. Note that we evaluate the Jacobian at the first horizon step $h=1$, where the model input is the most recent observed state at $h=0$, so the metric reflects the learned local one-step transition behavior around physically realized test states. For the calculation of the Jacobian monotonicity score of the supply temperature input, we only consider valve openings above the order of the positioning resolution of 1\%.

\section{Results and analysis}
In this section, we present and discuss the results of the three defined evaluation set-ups for indoor temperature forecasting, showcasing different data availability as well as different autoregressive rollout lengths to evaluate their performance and robustness.
As described in section \ref{sec:dataset}, the low data availability experiment aims at evaluating the impact of physical inductive bias in the common real-world case of limited historical data.
The cross-operation generalization experiment has the purpose of investigating if the physical inductive biases increase robustness when relative contributions of thermal interactions change.
The high data availability experiment's objective is to assess whether the physical inductive bias still brings benefits to a model when sufficient data is accessible.
Finally, we also evaluate \gls*{kgnn} in a sensitivity and ablation study of all the components of our proposed framework to assess their individual contributions to predictive accuracy and physical consistency.

\subsection{Low data availability experiment}
In this experiment, we evaluate whether the incorporated structural and physical inductive biases improve model performance when limited historical data is available, as encountered in many real-world situations. 
In the following, we analyze performance for 6 hours prediction horizon, investigate error growth by increasing horizon and variation across rooms, and examine a long rollout experiment with 24 hours prediction horizon.

\subsubsection{Performance analysis}
To analyze the effects of incorporating physical biases on the performance, we show the predictive accuracy and spatiotemporal consistency metrics over a 6 hours prediction horizon in Table~\ref{tab:accuracy_march_6h}. We make three key observations. First, the persistence model has a competitive performance in terms of RMSE, MAE and TGVR, getting close to the performance of LSTM, LSTM-GCN and RC. This underlines the relatively strong performance of the persistence model due to the slowly varying and autocorrelated dynamics of indoor temperature.
Second, we see that integrating physical structure can help with performance. When comparing LSTM and LSTM-GCN, we observe that the graph structure leads to a lower MAE, TGVR and higher Pearson correlation. In comparison, the linearity and coefficient assumption of the RC model seem to be to restrictive. PCNN outperforms the data-driven models FFNN, LSTM, showing that a nonlinear part besides an RC formulation can add more modeling flexibility and performance benefits.
Third, the \gls*{kgnn} displays the best performance across all metrics. In terms of predictive accuracy metrics, \gls*{kgnn} achieves a 28\% RMSE and 36\% MAE improvement over the second-best performing model PCNN. It also shows the highest preservation of spatial thermal structure with a TGVR of 5.06 \%, and the strongest temporal shape agreement with a Pearson correlation of 0.91.
Also note that the adapted PCGNN* performs better than the original PCGNN, exactly the opposite for the performance of PCNN* and PCNN. While the inclusion of further sources in PCGNN* has a positive effect on performance, the different normalization and heat source formulation appears to have a deteriorating effect for PCNN*. This highlights the difficulty in benchmarking methodologies from other works.

\begin{table}[h]
    \centering
    \caption{Mean and standard deviation across three seeds of predictive accuracy and spatiotemporal consistency metrics on test set for 6 hours (24 steps) prediction horizon in the low data availability experiment.}
\begin{tabular}{lrrrrr}
\toprule
Model & $\mathrm{RMSE}\,[^\circ C] \downarrow $ & $\mathrm{MAE}\,[^\circ C] \downarrow$ & $\mathrm{TGVR}\,[\%] \downarrow$ & $\mathrm{Pearson} \uparrow$ \\
\midrule
PER & 0.68 $\pm$ 0.00 & 0.46 $\pm$ 0.00 & 13.32 $\pm$ 0.00 &  0.69 $\pm$ 0.00 \\
FFNN & 0.56 $\pm$ 0.00 & 0.40 $\pm$ 0.00 & 21.30 $\pm$ 1.99 &  0.77 $\pm$ 0.00 \\
LSTM & 0.61 $\pm$ 0.01 & 0.44 $\pm$ 0.01 & 20.43 $\pm$ 0.84 &  0.73 $\pm$ 0.00 \\
LSTM-GCN & 0.67 $\pm$ 0.04 & 0.36 $\pm$ 0.03 & 10.08 $\pm$ 1.23 &  0.75 $\pm$ 0.02 \\
RC & 0.67 $\pm$ 0.00 & 0.45 $\pm$ 0.00 & 11.24 $\pm$ 0.04 &  0.76 $\pm$ 0.00 \\
PCNN & 0.51 $\pm$ 0.02 & 0.36 $\pm$ 0.01 & 14.34 $\pm$ 2.07 &  0.83 $\pm$ 0.01 \\
PCNN* & 1.28 $\pm$ 0.08 & 0.94 $\pm$ 0.04 & 22.62 $\pm$ 2.01 &  0.48 $\pm$ 0.05 \\
PCGNN & 0.76 $\pm$ 0.08 & 0.48 $\pm$ 0.05 & 14.49 $\pm$ 0.18 &  0.66 $\pm$ 0.05 \\
PCGNN* & 0.66 $\pm$ 0.02 & 0.43 $\pm$ 0.01 & 18.62 $\pm$ 0.86 &  0.72 $\pm$ 0.01 \\ \midrule
\gls*{kgnn} & \textbf{0.37 $\pm$ 0.00} & \textbf{0.23 $\pm$ 0.01} &  \textbf{5.06 $\pm$ 0.72} & \textbf{0.91 $\pm$ 0.00} \\
\bottomrule
\end{tabular}
        \label{tab:accuracy_march_6h}
\end{table}

\begin{figure}[h]
	\centering
	\includegraphics[width=1.0\linewidth]{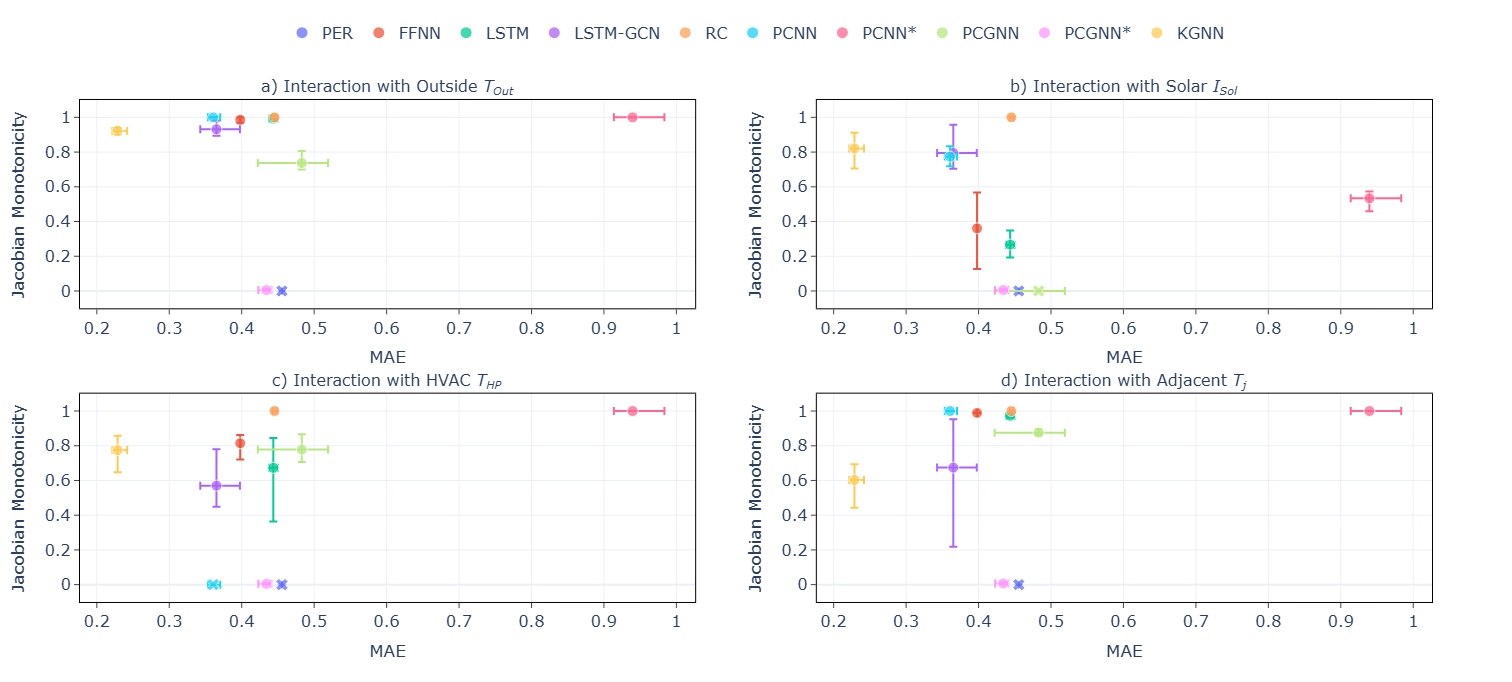}
	\caption{Jacobian monotonicity for four different inputs plotted against MAE in the low data availability experiment. Each marker shows a model's mean MAE and mean Jacobian monotonicity across three seeds. Horizontal and vertical whiskers show the observed minimum and maximum across seeds for the respective metric. The cross marker denotes that this input is not used for the particular model.} \label{fig:jacobian_monotonicity_vs_mae_march}
\end{figure}

Complementary, we also look at the physical response consistency metrics over a 6 hours prediction horizon with respect to four representative variables outdoor temperature, solar radiation, HVAC heating cooling power, supply temperature and neighboring indoor temperatures, in Figure~\ref{fig:jacobian_monotonicity_vs_mae_march}. On the subplots, the Jacobian monotonicity is plotted against the MAE to examine the trade-off between predictive performance and physical consistency.
We observe that RC model achieves 100 \% monotonicity for all inputs by design. Similarly, PCNN also displays perfect monotonicity for the given inputs except for solar radiation, where monotonicity settles around 80\%. This reduction can be explained by the residual LSTM modeling the solar radiation term having no monotonicity guarantees built-in.
The data-driven models (FFNN, LSTM, LSTM-GCN) exhibit very high monotonicity above 90\% for outdoor temperature and adjacent rooms, but struggle with supply temperature and solar radiation. Especially solar radiation appears to pose difficulties, where LSTM monotonicity drops to around 30\% seed average.
In case of \gls*{kgnn}, we see the monotonicity being very high for outdoor temperature and solar radiation, whereas supply and adjacent room temperatures have moderate to high monotonicity above 60\% on average. Therefore, \gls*{kgnn} achieves high predictive accuracy while maintaining moderate to high input monotonicity.

\subsubsection{Temporal error growth and spatial error variation}
\begin{figure}[h]
	\centering
	\includegraphics[width=1.0\linewidth]{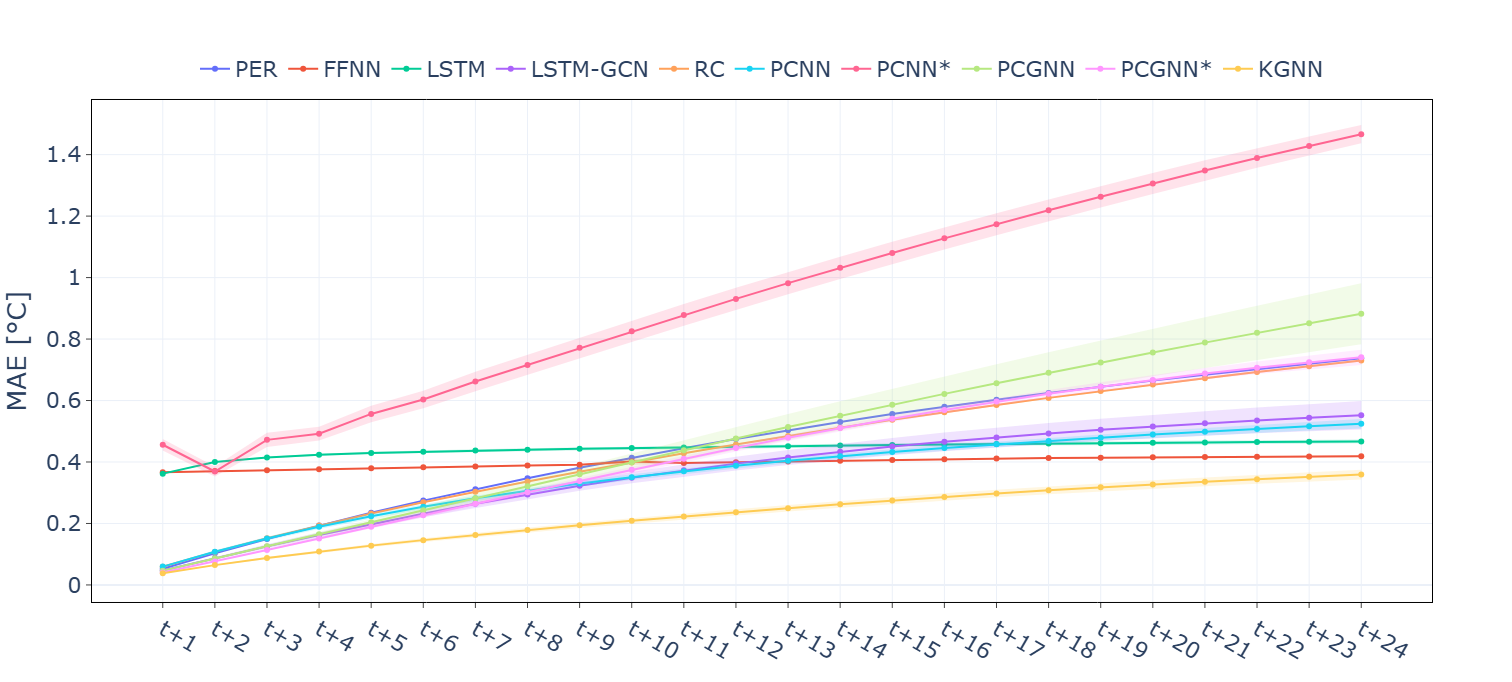}
	\caption{MAE for each prediction horizon and model with an uncertainty band indicating variability across random seeds in the low data availability experiment.} \label{fig:horizon_plot_mae_march}
\end{figure}

\begin{figure}[h]
	\centering
	\includegraphics[width=1.0\linewidth]{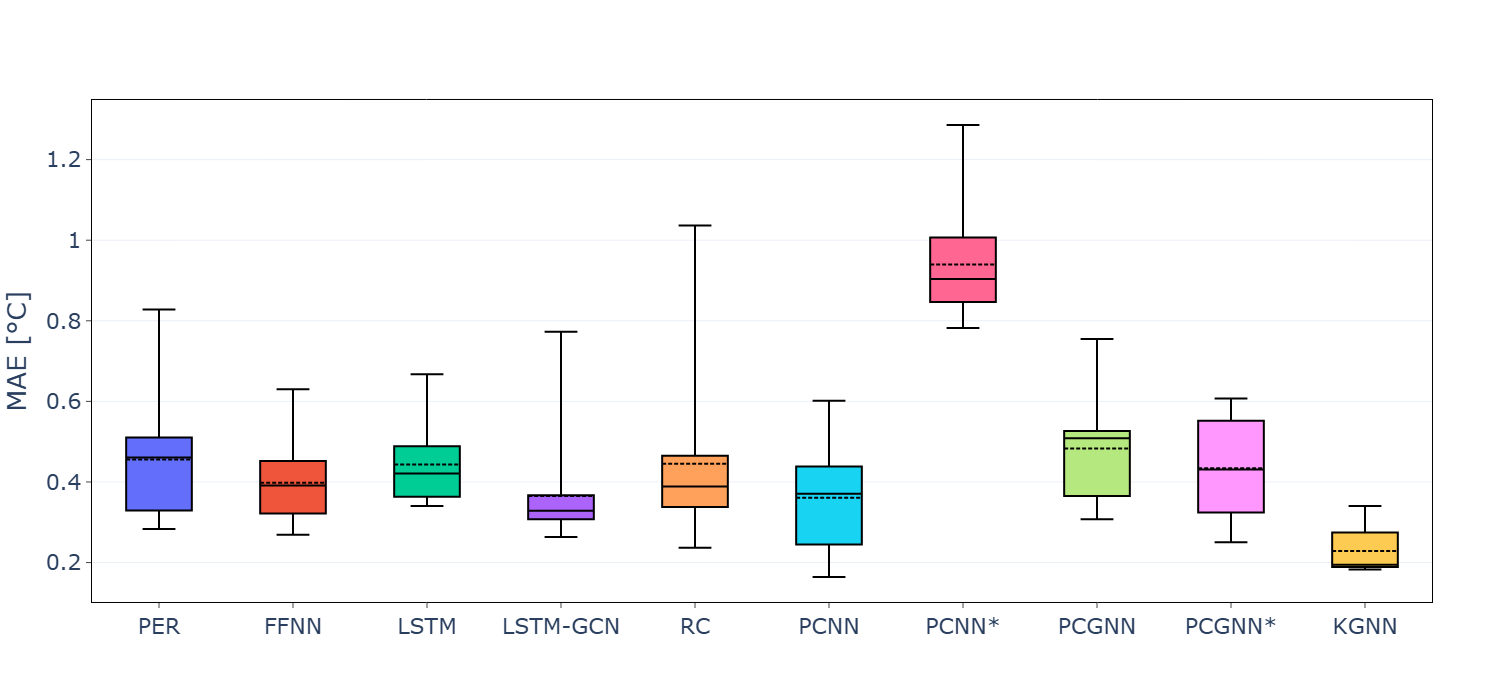}
	\caption{Boxplot of MAE across rooms for each model, with mean as dashed line and median as solid line.} \label{fig:room_error_plot_mae_march}
\end{figure}

To assess how prediction errors evolve over increasing forecast horizons and vary across rooms, we investigate both temporal and spatial stability.
The temporal prediction stability across the horizon for all models is shown for MAE in Figure~\ref{fig:horizon_plot_mae_march}.
We can discern two trends. First, the data-driven models FFNN and LSTM start with considerably high MAE around 0.37 and only slightly accumulate error during rollout. In both models, the direct function mapping of the next temperature may more readily learn a regression toward typical indoor temperature levels, introducing a short-term bias but also implicitly stabilizing the recursive rollout.
Second, with exception of PCNN*, all remaining models start of with a very low one-step MAE below 0.06. However, the majority of models exhibit a high error accumulation during rollout. \gls*{kgnn} has the lowest MAE error accumulation over the 6 hour prediction horizon. \\
The spatial error variation across rooms is displayed in the MAE boxplot in Figure \ref{fig:room_error_plot_mae_march}. We observe \gls*{kgnn} having the lowest mean, median as well as overall variability among all models. The highest MAE outlier spread exhibits the RC model, while PCGNN* displays the highest MAE inter-quantile range.

\subsubsection{Long rollout}

To study the models' behavior under longer-term thermal dynamics and accumulating prediction error, we additionally evaluate prediction horizon of 24 hours (96 steps) in Table~\ref{tab:accuracy_march_24h}. 
From the table, we notice that the FFNN displays the lowest RMSE and MAE across the prediction horizon, \gls*{kgnn} shows the lowest TGVR, and both are tied on the Pearson correlation. However, the CVR of 0.72 indicates that the FFNN produces overly smooth predictions and underestimates the observed temperature variability. This is consistent with the hypothesis that directly mapping the current state to the next temperature encourages the model to learn a stronger empirical tendency toward typical indoor temperature levels. In contrast, \gls*{kgnn} displays a CVR of 1.02 indicating a more faithful dynamics range to the true dynamics. The better CVR compared to the data-driven models FFNN and LSTM also shows in other time-stepper models such as PCNN and PCGNN*, suggesting that time-stepper models can learn a more accurate local transition function, however at the expense of a higher error propagation across rollout.

\begin{table}[h]
    \centering
    \caption{Mean and standard deviation across three seeds of predictive accuracy and spatiotemporal consistency metrics on test set for 24 hours (96 steps) prediction horizon in the long rollout case.}
\begin{tabular}{lrrrrrr}
\toprule
Model & $\mathrm{RMSE}\,[^\circ C] \downarrow$ & $\mathrm{MAE}\,[^\circ C] \downarrow$ &  $\mathrm{TGVR}\,[\%] \downarrow$ & $\mathrm{Pearson}\uparrow$ & $\mathrm{CVR}\to 1$ \\
\midrule
PER & 1.04 $\pm$ 0.00 & 0.75 $\pm$ 0.00 & 28.14 $\pm$ 0.00 & 0.31 $\pm$ 0.00 & \textbf{1.01 $\pm$ 0.00} \\
FFNN & \textbf{0.59 $\pm$ 0.01} & \textbf{0.41 $\pm$ 0.00} & 21.90 $\pm$ 1.54 & 0.75 $\pm$ 0.01 & 0.72 $\pm$ 0.03 \\
LSTM & 0.63 $\pm$ 0.01 & 0.45 $\pm$ 0.01 & 19.73 $\pm$ 0.94 & 0.72 $\pm$ 0.01 & 0.72 $\pm$ 0.02 \\
LSTM-GCN & 1.01 $\pm$ 0.05 & 0.52 $\pm$ 0.06 & 20.04 $\pm$ 2.06 & 0.52 $\pm$ 0.07 & 1.27 $\pm$ 0.06 \\
RC & 1.16 $\pm$ 0.00 & 0.80 $\pm$ 0.00 & 23.55 $\pm$ 0.09 & 0.45 $\pm$ 0.00 & 1.34 $\pm$ 0.01 \\
PCNN & 0.82 $\pm$ 0.10 & 0.57 $\pm$ 0.07 & 30.12 $\pm$ 1.96 & 0.60 $\pm$ 0.03 & 1.07 $\pm$ 0.17 \\
PCNN* & 2.04 $\pm$ 0.06 & 1.52 $\pm$ 0.04 & 22.61 $\pm$ 1.25 & 0.37 $\pm$ 0.06 & 2.38 $\pm$ 0.13 \\
PCGNN & 1.76 $\pm$ 0.30 & 1.29 $\pm$ 0.22 & 27.64 $\pm$ 1.60 & 0.29 $\pm$ 0.07 & 1.63 $\pm$ 0.20 \\
PCGNN* & 1.22 $\pm$ 0.31 & 0.83 $\pm$ 0.20 & 39.81 $\pm$ 1.43 & 0.26 $\pm$ 0.11 & 1.07 $\pm$ 0.36 \\ \midrule
\gls*{kgnn} & 0.64 $\pm$ 0.03 & 0.43 $\pm$ 0.03 & \textbf{17.52 $\pm$ 3.34} & \textbf{0.75 $\pm$ 0.01} & 1.02 $\pm$ 0.05 \\
\bottomrule
\end{tabular}
        \label{tab:accuracy_march_24h}
\end{table}

\subsection{Cross-operation generalization experiment}
\begin{figure}[h]
	\centering
	\includegraphics[width=1.0\linewidth]{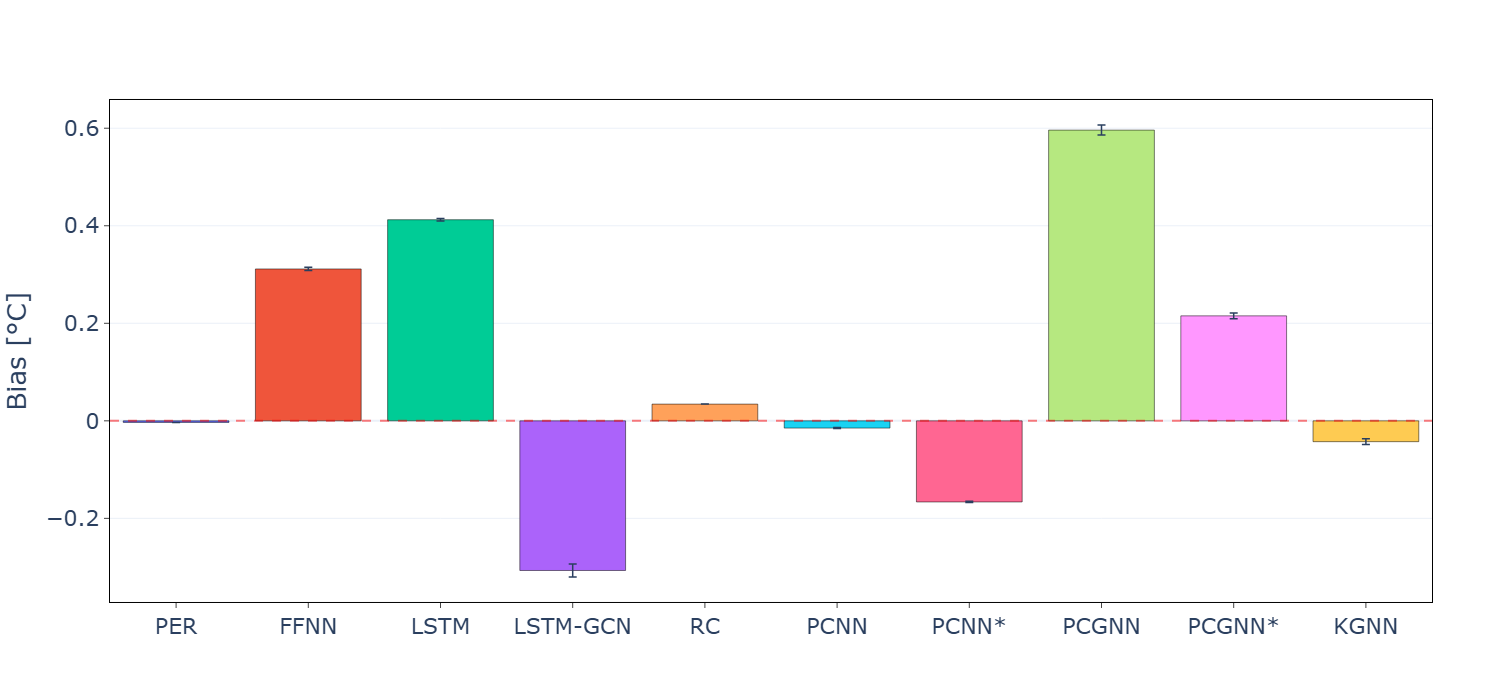}
	\caption{Bar plot of the bias error for all models with mean and standard deviation across three seeds on the test set. The zero bias is indicated with a red dashed line.} \label{fig:bias_plot_september}
\end{figure}

\begin{figure}[h]
	\centering
	\includegraphics[width=1.0\linewidth]{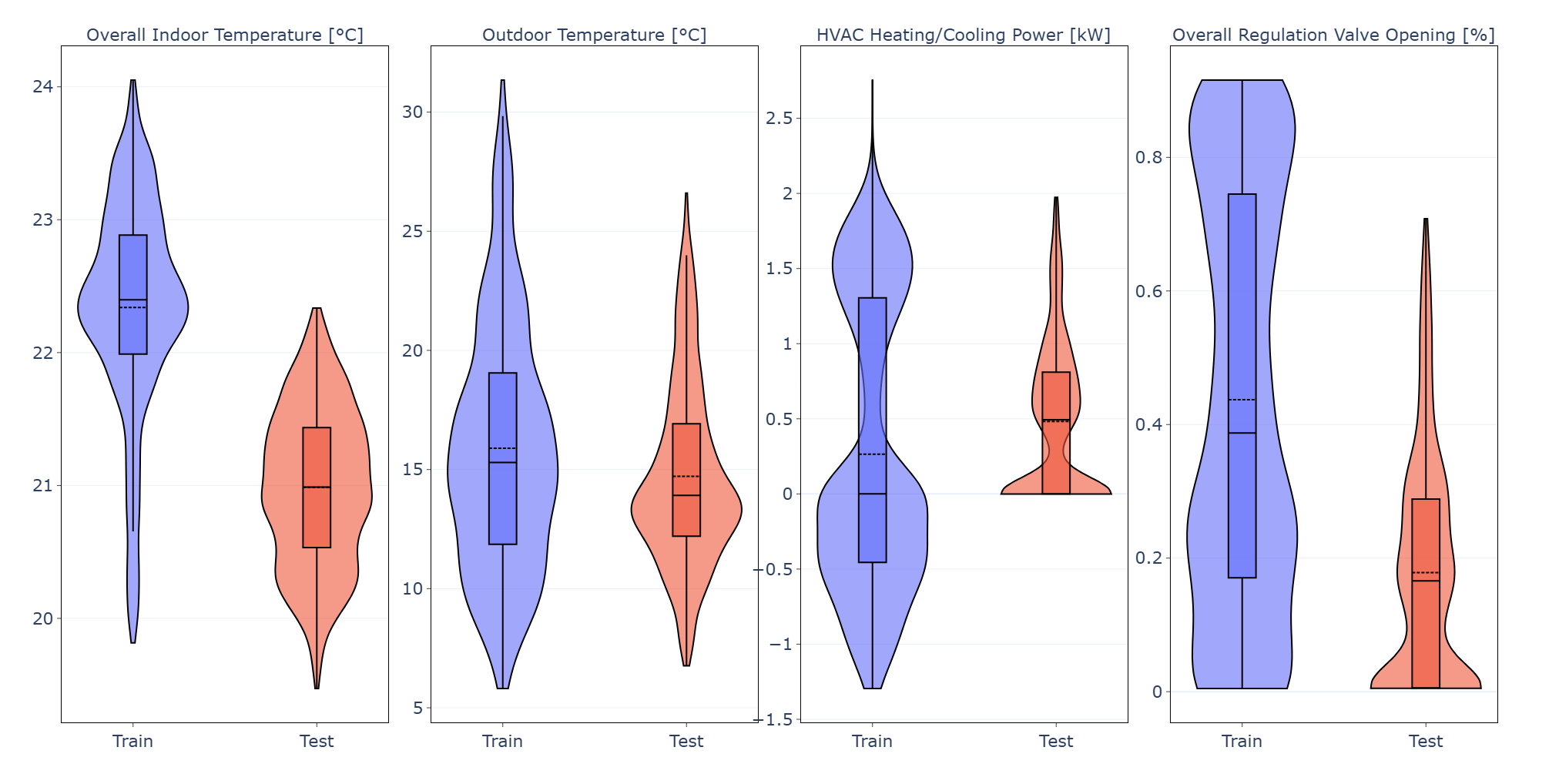}
	\caption{Violin plots for overall indoor temperature, outdoor temperature, HVAC heating/cooling power and overall regulation valve openings, indicating the distribution shift between training and test set. The median is indicated as solid line and the mean as dashed line.} \label{fig:distribution_shift_september}
\end{figure}

In order to show the model robustness under changing operation conditions, we design a cross-operation generalization experiment where September 2022 is utilized as training set and October 2022 as test set. We selected these two months because of their temporal proximity, while still representing distinct operating conditions: September includes both heating and cooling operation, whereas October is characterized by heating only. This setting requires the models to generalize across seasonal distribution shifts in weather conditions and HVAC operating regimes. The predictive accuracy and spatiotemporal consistency metrics of the cross-operation experiment is shown in Table~\ref{tab:accuracy_september_6h}. We observe two tendencies in the table.
As first tendency, the data-driven models FFNN, LSTM and LSTM-GCN perform worse or close to persistence baseline for all metrics. This performance drop can be traced back to a model bias due to the distribution shift between training and test set. We plot the bias as difference between predicted and true indoor temperature in Figure~\ref{fig:bias_plot_september}. We see that FFNN and LSTM introduce a positive bias above 0.3 $^\circ C$, while LSTM-GCN is around -0.3 $^\circ C$. In a similar manner, the models PCGNN, PCGNN*, PCNN* do not outperform persistence owing to a large bias. The large bias for these models can be explained by the operational distribution shift, as shown in Figure~\ref{fig:distribution_shift_september}. In this figure, we notice that the overall indoor temperature has a mean shift of around 1.4 $^\circ C$ due to a distribution shift of outdoor temperature and HVAC operation. Specifically, September includes both heating and cooling whereas October experiences only heating  with an additional change in regulation valve openings.
As second tendency, the RC, PCNN and \gls*{kgnn} handle the distribution shift well thanks to their physical bias. The best performance in cross-operation generalization exhibits \gls*{kgnn}, with a 20\% relative improvement in RMSE and MAE over the second best method RC and 1.5\% absolute improvement in TGVR.

\begin{table}[h]
    \centering
    \caption{Mean and standard deviation across three seeds of predictive accuracy and spatiotemporal consistency metrics on test set for 6 hours (24 steps) prediction horizon in the cross-operation generalization experiment.}
\begin{tabular}{lrrrr}
\toprule
Model & $\mathrm{RMSE}\,[^\circ C]\downarrow$ & $\mathrm{MAE}\,[^\circ C]\downarrow$ & $\mathrm{TGVR}\,[\%]\downarrow$ & $\mathrm{Pearson}\uparrow$ \\
\midrule
PER & 0.50 $\pm$ 0.00 & 0.34 $\pm$ 0.00 & 2.06 $\pm$ 0.00 & 0.85 $\pm$ 0.00 \\
FFNN & 0.69 $\pm$ 0.05 & 0.56 $\pm$ 0.04 & 16.08 $\pm$ 2.37 & 0.77 $\pm$ 0.02 \\
LSTM & 0.80 $\pm$ 0.02 & 0.67 $\pm$ 0.03 & 20.52 $\pm$ 1.46 & 0.68 $\pm$ 0.01 \\
LSTM-GCN & 0.70 $\pm$ 0.11 & 0.44 $\pm$ 0.08 & 4.72 $\pm$ 1.01 & 0.84 $\pm$ 0.02 \\
RC & 0.31 $\pm$ 0.00 & 0.21 $\pm$ 0.00 & 2.29 $\pm$ 0.00 & 0.94 $\pm$ 0.00 \\
PCNN & 0.39 $\pm$ 0.03 & 0.27 $\pm$ 0.02 & 5.02 $\pm$ 0.92 & 0.91 $\pm$ 0.01 \\
PCNN* & 0.84 $\pm$ 0.01 & 0.65 $\pm$ 0.02 & 27.33 $\pm$ 2.62 & 0.61 $\pm$ 0.00 \\
PCGNN & 0.96 $\pm$ 0.18 & 0.69 $\pm$ 0.13 & 15.91 $\pm$ 8.00 & 0.66 $\pm$ 0.13 \\
PCGNN* & 0.59 $\pm$ 0.08 & 0.35 $\pm$ 0.04 & 3.11 $\pm$ 0.24 & 0.87 $\pm$ 0.02 \\ \midrule
\gls*{kgnn} & \textbf{0.25 $\pm$ 0.03} & \textbf{0.17 $\pm$ 0.02} & \textbf{0.80 $\pm$ 0.16} & \textbf{0.97 $\pm$ 0.00} \\
\bottomrule
\end{tabular}
    \label{tab:accuracy_september_6h}
\end{table}

\subsection{High data availability experiment}
Complementing the low data experiment, we also design a high data availability setting to assess how well the different models exploit a larger training datasets and whether their relative advantages persist. Hereby, we take the training set from February 2022 to January 2023, while February 2023 to January 2024 serves as test set. This also implies that the models need to generalize across the two years.\\
The predictive accuracy and spatiotemporal consistency results are displayed in Table~\ref{tab:accuracy_2years_6h} and reveal three trends.
First, with the exception of PCNN*, all models achieve a high pearson correlation above 0.9.
Second, \gls*{kgnn} exhibits the best performance across all metrics, with a relative improvement of 33\% on MAE, relative improvement of 30\% on RMSE and absolute improvement of 2\% compared to follow-up model PCNN.
Third, the persistance model has again a competitive performance. LSTM performs worse than the persistence model, and LSTM-GCN are very close to its performance. The FFNN improves on RMSE over the persistence model, but has comparable MAE, Pearson and considerably higher TGVR. From the physics-based group, only RC, PCNN and \gls*{kgnn} can beat persistence model. PCNN improves RC, PCGNN is too restrictive but similar MAE to persistence. It is also noticeable that models with a physics bias or graph structure improve on the TGVR compared to the persistence model. Similar relationships emerge when calculating the seasonal MAE as show in Figure~\ref{fig:seasonal_error_plot_mae_2years} in the Appendix, showing that the relative performances are stable across seasons.

\begin{table}[h]
    \centering
    \caption{Mean and standard deviation across three seeds of predictive accuracy and spatiotemporal consistency metrics on test set for 24 hours (96 steps) prediction horizon in the high data availability experiment.}
\begin{tabular}{lrrrr}
\toprule
Model & $\mathrm{RMSE}\,[^\circ C] \downarrow$ & $\mathrm{MAE}\,[^\circ C]\downarrow$ & $\mathrm{TGVR}\,[\%]\downarrow$ & $\mathrm{Pearson}\uparrow$ \\
\midrule
PER & 0.54 $\pm$ 0.00 & 0.35 $\pm$ 0.00 & 5.73 $\pm$ 0.00 & 0.94 $\pm$ 0.00 \\
FFNN & 0.48 $\pm$ 0.02 & 0.35 $\pm$ 0.02 & 14.45 $\pm$ 0.44 & 0.95 $\pm$ 0.00 \\
LSTM & 0.62 $\pm$ 0.07 & 0.44 $\pm$ 0.05 & 13.54 $\pm$ 4.37 & 0.92 $\pm$ 0.02 \\
LSTM-GCN & 0.53 $\pm$ 0.05 & 0.32 $\pm$ 0.01 & 5.34 $\pm$ 1.43 & 0.95 $\pm$ 0.00 \\
RC & 0.43 $\pm$ 0.00 & 0.26 $\pm$ 0.00 & 4.11 $\pm$ 0.02 & 0.96 $\pm$ 0.00 \\
PCNN & 0.37 $\pm$ 0.01 & 0.24 $\pm$ 0.01 & 3.67 $\pm$ 0.34 & 0.97 $\pm$ 0.00 \\
PCNN* & 1.05 $\pm$ 0.07 & 0.79 $\pm$ 0.05 & 23.61 $\pm$ 0.91 & 0.86 $\pm$ 0.01 \\
PCGNN & 0.62 $\pm$ 0.15 & 0.34 $\pm$ 0.04 & 5.85 $\pm$ 0.28 & 0.92 $\pm$ 0.04 \\
PCGNN* & 0.58 $\pm$ 0.15 & 0.35 $\pm$ 0.09 & 7.36 $\pm$ 0.81 & 0.94 $\pm$ 0.01 \\ \midrule
\gls*{kgnn} & \textbf{0.26 $\pm$ 0.01} & \textbf{0.16 $\pm$ 0.01} & \textbf{1.64 $\pm$ 0.08} & \textbf{0.99 $\pm$ 0.00} \\
\bottomrule
\end{tabular}
    \label{tab:accuracy_2years_6h}
\end{table}

\begin{figure}[h]
	\centering
	\includegraphics[width=1.0\linewidth]{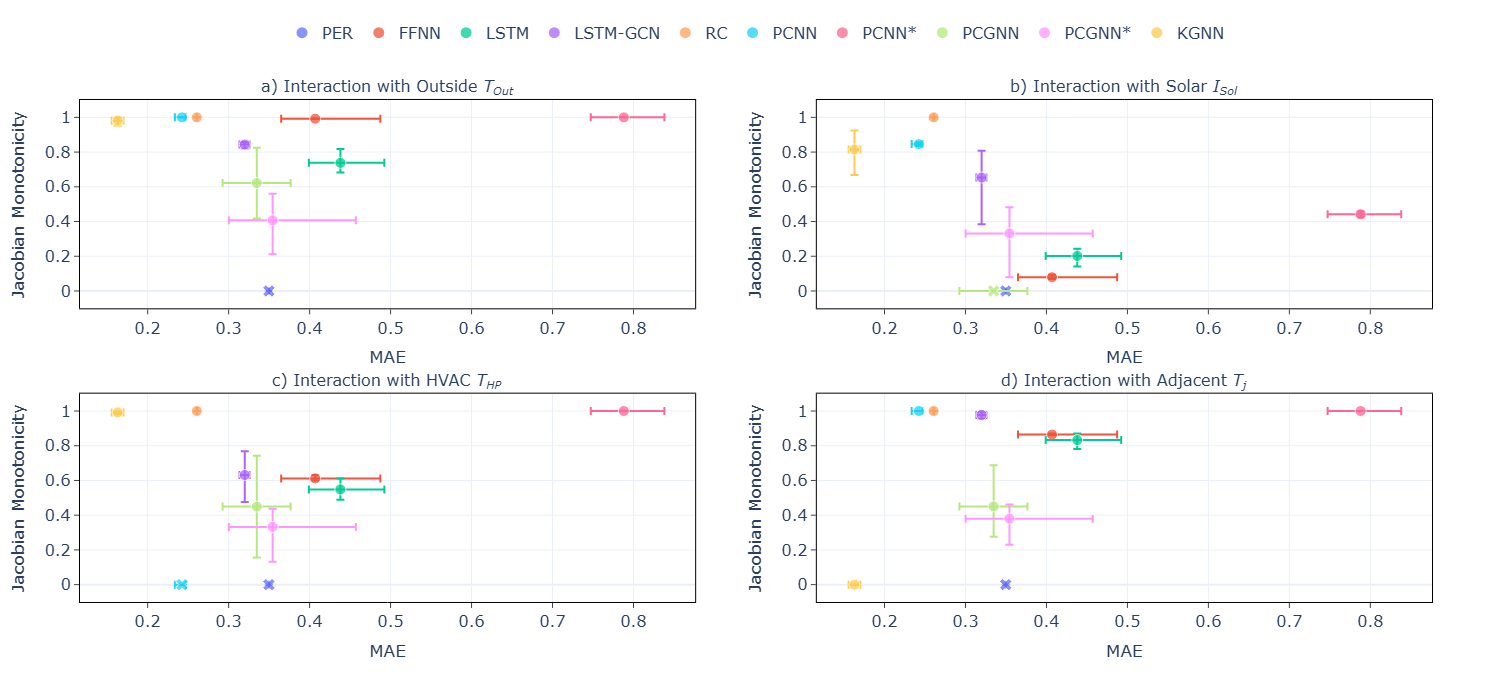}
	\caption{Jacobian monotonicity of four different inputs plotted against MAE in the high data availability experiment. Each marker shows a model's mean MAE and mean Jacobian monotonicity across three seeds. Horizontal and vertical whiskers show the observed minimum and maximum across seeds for the respective metric. The cross marker denotes that this input is not used for the particular model.} \label{fig:jacobian_monotonicity_vs_mae_2years}
\end{figure}

\begin{figure}[h]
	\centering
	\includegraphics[width=1.0\linewidth]{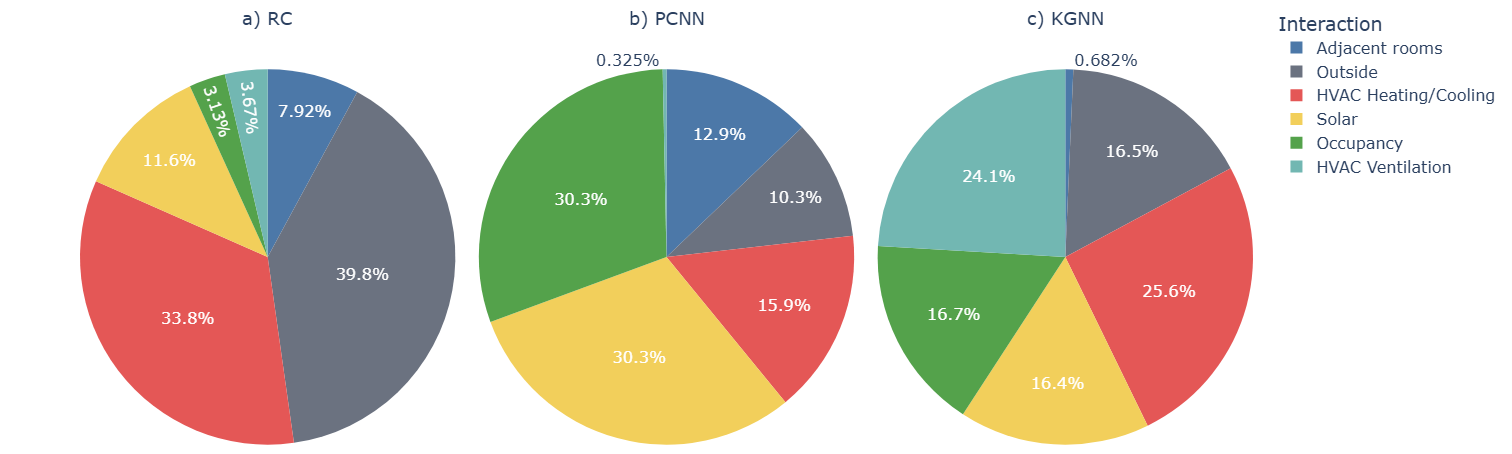}
	\caption{Pie plot of the overall relative attribution of each interaction to the prediction averaged across seeds for RC model, PCNN and \gls*{kgnn} in the high data availability experiment. Note that for PCNN, the residual attribution was divided equally among solar and occupancy for comparability.} \label{fig:contribution_pie_plot_2years}
\end{figure}

Complementary, we show the relationship between MAE and Jacobian monotonicity for different inputs in Figure~\ref{fig:jacobian_monotonicity_vs_mae_2years}.
The RC model has a JM of 100\% in all cases, but exhibits worse MAE on average than PCNN. PCNN also shows 100\% JM in all cases thanks to restricting its coefficients, but does not so for solar radiation due to the encoder-LSTM-decoder. Further, both PCGNN and PCGNN* display a high variabiliy across seeds and are not able to achieve a JM above 80\% on average despite the restrictive first-order response formulation.
In case of \gls*{kgnn}, the JM for outdoor temperature, solar radiation and supply temperature is above 80\% on average, while having the lowest MAE. Interestingly, the JM of adjacent room temperatures is close to zero. When inspecting the distribution of the gradients for the Figure~\ref{fig:jacobian_adjacency_distribution_2years} in the Appendix, we notice that they are of very small magnitude around zero. This insensitivity is also supported by comparing KGNN against a variant without room-to-room edges in Table~\ref{fig:jacobian_adjacency_distribution_2years} in Appendix, where overall accuracy as well as for accuracy during periods with larger adjacent room temperature differences stays within +/- 0.01 MAE.
We interpret that under abundant data, \gls*{kgnn} learns dynamics that tend to be room-local, suggesting that inter-room conductive exchange is small or weakly identifiable relative to self-inertia and exogenous effects. Nevertheless, while \gls*{kgnn} may no longer rely on adjacent room temperatures, it still benefits from structured decomposition of the dynamics into typed physical interaction channels and shared local functions. One possible explanation for this circumstance is the small median room temperature increment of only about 0.007 °C in the training set (February 2022 - January 2023), as seen in Table~\ref{tab:data_statistics} in the Appendix. For such small temperature increments, the marginal predictive contribution of inter-room heat transfer may be small relative to self-inertia, HVAC, outside temperature, solar radiation and occupancy.\\
While PCNN and RC display higher Jacobian monotonicity than \gls*{kgnn}, it is also instructive to look at the relative shares from the respective interactions to the prediction, as given in Figure~\ref{fig:contribution_pie_plot_2years} over the test year averaged across seeds.
The RC model assigns the largest share to outside-air exchange with almost 40\%. This strong outside dominance suggests that this component may absorb effects that are not represented separately with enough flexibility, such as envelope solar effects, ventilation-related effects, or other unmodelled dynamics.
In the PCNN subplot, the residual component, represented by the combined solar and occupancy contribution, accounts for almost 61\% share. This indicates that the largest part is explained by the residual component rather than the parameterized terms. Since the physical and residual components are optimized jointly, the residual may absorb effects that are not fully captured by the parametrized components, which reduces the interpretability of the attribution.
In the \gls*{kgnn} subplot, the contributions are distributed more evenly across the main interaction channels. HVAC-related effects remain dominant overall, while outside air, solar gains, and occupancy each account for a substantial but smaller share. The contributions from adjacent rooms are around 0.7\% and likely underestimated. This pattern is physically plausible for an office building, where active conditioning is expected to be the main driver of room-temperature dynamics, but envelope exchange, internal gains, and solar or lighting gains also contribute meaningfully. Compared with RC and PCNN, the \gls*{kgnn} attribution is less concentrated in a single channel, suggesting that its interaction-specific message-passing structure separates the different thermal effects more effectively.

\subsection{Architecture sensitivity and ablation}
In this subsection, we evaluate architecture sensitivity and ablation to quantify the contribution of the individual design components in \gls*{kgnn} to accuracy and physical consistency. To this end, we employ the low data availability setting where architectural inductive biases are expected to have the strongest influence. The ablations investigate the influence of historical window size on the utilization of temporal information, the number of message-passing rounds on spatial information propagation, node and edge attributes on the integration of building-specific information, additional physical constraints on the trade-off between physical consistency and model flexibility, as well as source specialization in processor and decoder. Finally, we analyze the internal thermal interactions of \gls*{kgnn} to assess whether it develops a physically interpretable internal representation of building dynamics.

\subsubsection{Historical window sensitivity}
\begin{figure}[h]
	\centering
	\includegraphics[width=0.95\linewidth]{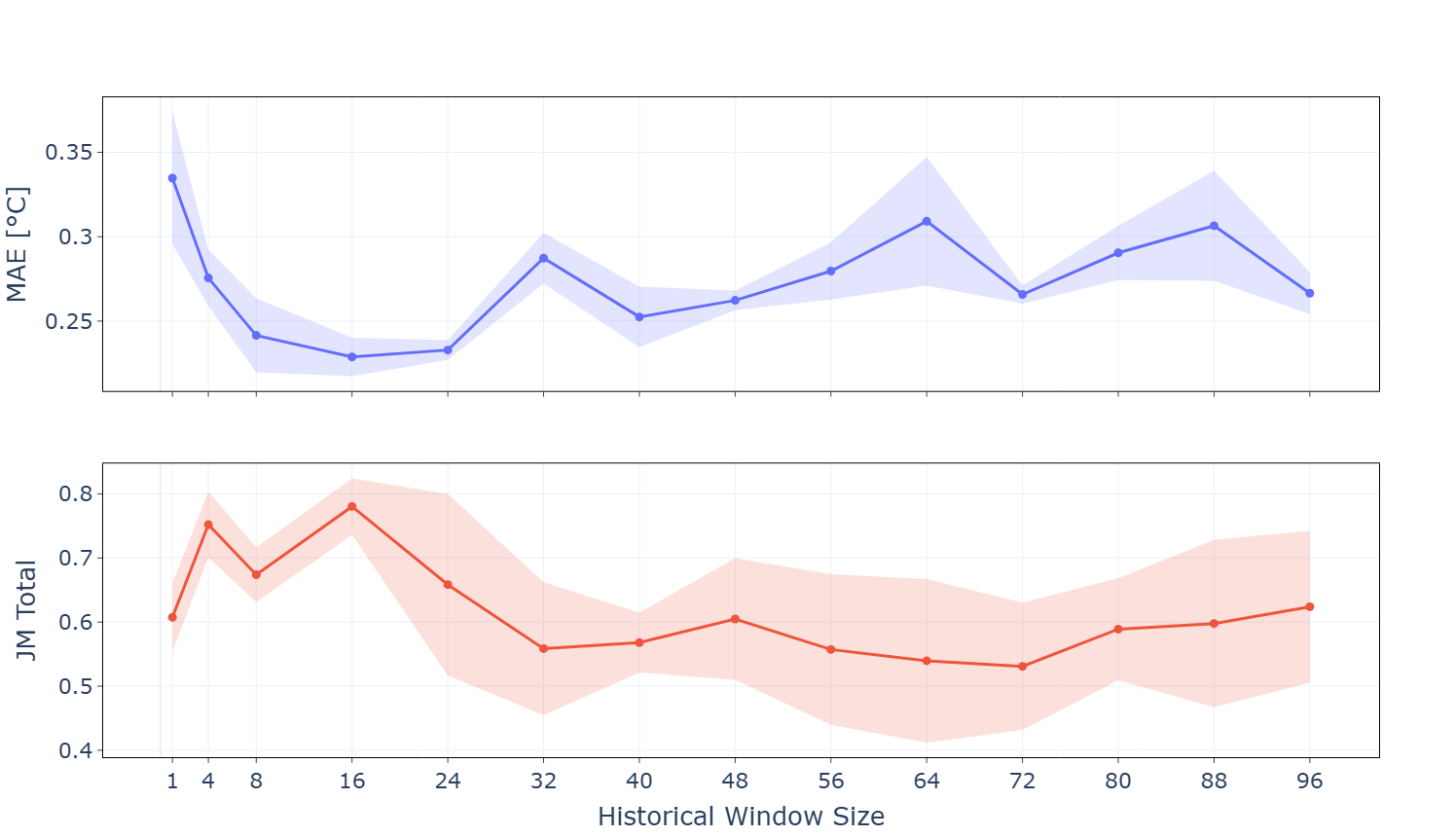}
	\caption{Ablation of historical window size in time steps in the low data availability experiment for MAE and total JM. For each window size, the variance across three seeds is indicated.} \label{fig:historical_window_ablation}
\end{figure}

We investigate the effect of the historical input window to determine the amount of temporal context required to adequately represent the thermal memory of the building. In Figure~\ref{fig:historical_window_ablation}, the increasing historical window size is plotted against MAE and Jacobian monotonicity. The window sizes are given in time steps, and the denoted Total Jacobian monotonicity is calculated as the average across outside, solar, supply temperature and adjacency monotonicity. We observe a MAE downward trend from a window size of 1 step until 16 steps (4 hours), followed by an upward trend and a stabilization from 56 steps (16 hours) onward. Reversely, we see a JM upward trend until window size of 16 steps (4 hours) with a JM of almost 80\%. Subsequently, a downward trend begins until 72 steps (18 hours) with a slight increase afterwards. We can conclude that an increase in window size improves performance only up to around 4 hours. Extending beyond this introduces redundant or weakly relevant information, leading to a deterioration of MAE and JM.

\subsubsection{Message passing sensitivity}
\begin{figure}[h]
	\centering
	\includegraphics[width=1.0\linewidth]{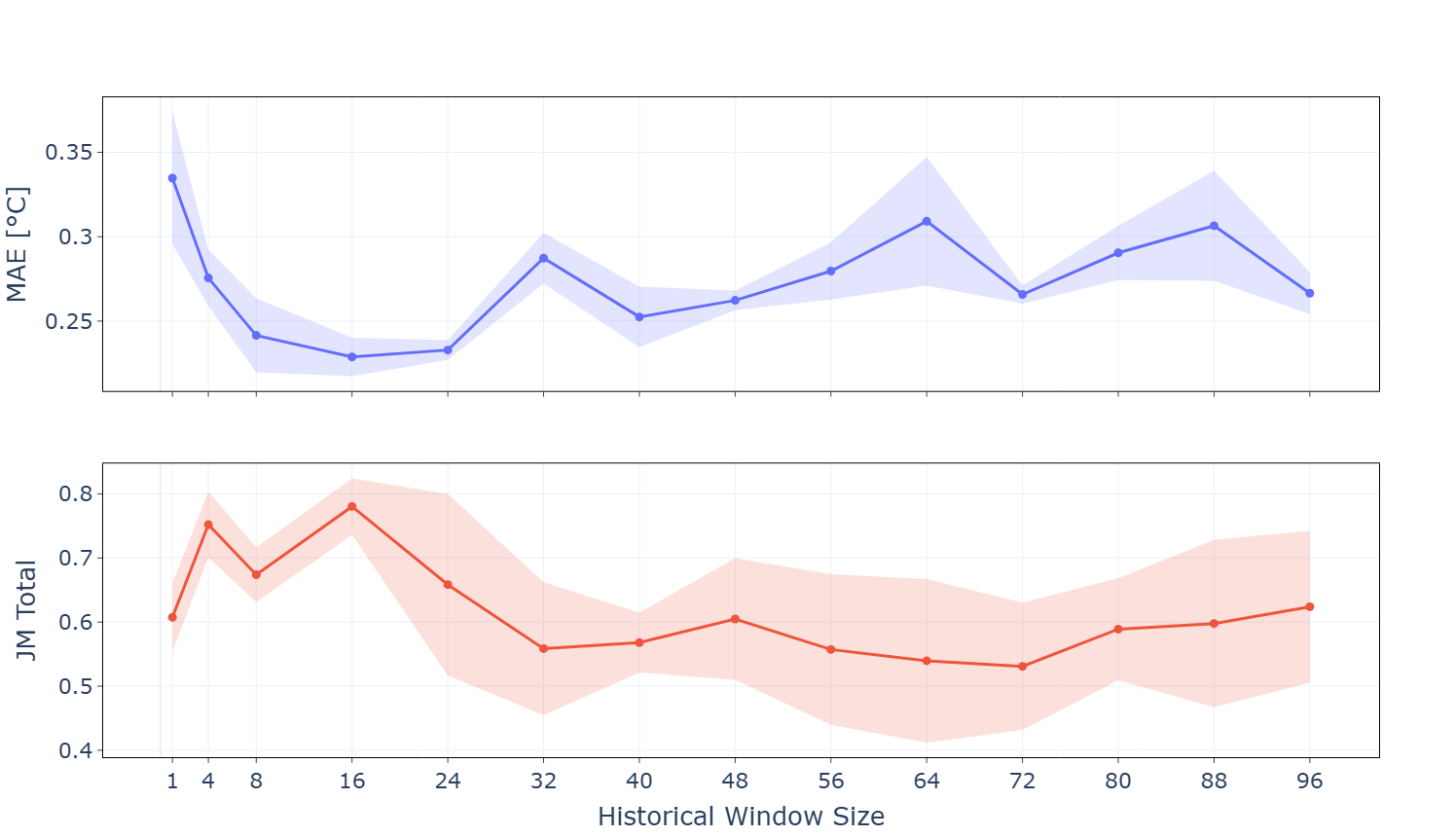}
	\caption{Ablation of message passing rounds in the low data availability experiment. For each message passing number, the Mean Absolute Error and error variance across three seeds is indicated.} \label{fig:message_passing_ablation}
\end{figure}

We examine the number of message-passing steps to assess the spatial receptive field required to represent thermal interactions within the building. The effect of increasing message passing steps on MAE and Jacobian monotonicity is shown in in Figure~\ref{fig:message_passing_ablation}. For both MAE and JM, we observe a performance improvement towards 2 steps. Afterwards, MAE deteriorates with increasing message passing steps, while JM stabilizes around 75\%. We interpret this result as indicating that 2 message passing steps optimally leverage the graph structure by capturing both direct and indirect neighboring information, whereas additional steps increasingly introduce redundant signals. Interestingly, the approximate stability of JM beyond 2 steps suggests that deeper propagation does not substantially alter the qualitative direction of the learned physical relationships.

\subsubsection{Node and edge attribute ablation}
\begin{figure}[h]
	\centering
	\includegraphics[width=1.0\linewidth]{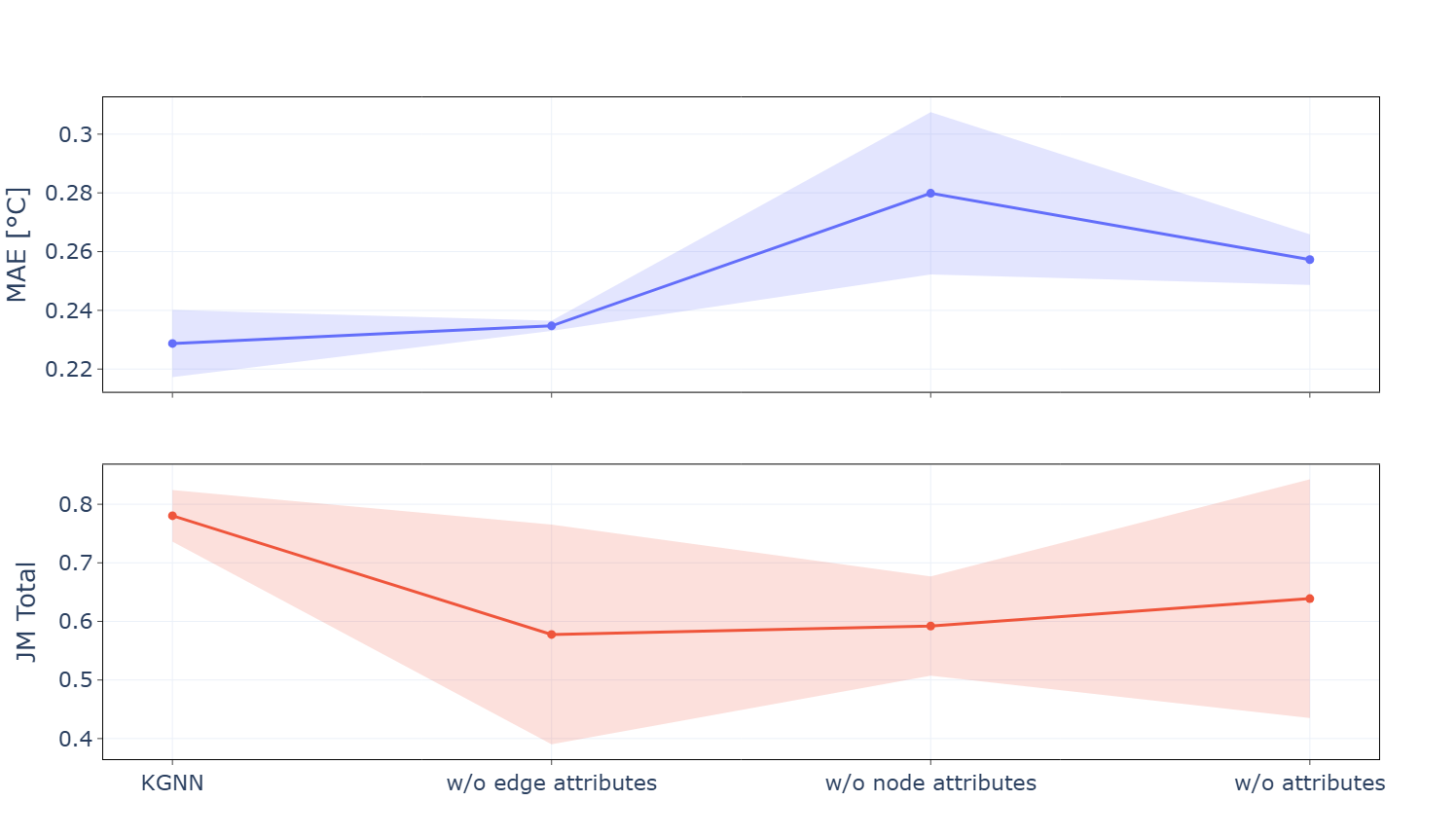}
	\caption{Ablation of node and edge attributes in the low data availability experiment, showing the mean performance and variance across seeds.} \label{fig:attributes_ablation}
\end{figure}

We ablate node and edge attributes to assess the contribution of explicit physical and structural metadata beyond the graph topology itself. In Figure~\ref{fig:attributes_ablation}, we plot the mean performance and variance of MAE against the total Jacobian
monotonicity calculated as the average across outside, solar, supply temperature and adjacency monotonicity. The best performance is obtained when both node and edge attributes are included, indicating that \gls*{kgnn} benefits from jointly characterizing the thermal properties of individual rooms and their pairwise interactions.
Retaining only node attributes incurs a small relative MAE loss of around 3\% on average, but substantial JM deterioration of around 20\%. This suggests that room-specific characteristics are particularly important for predicting indoor temperature dynamics accurately, but the interaction with edge attributes improves physical consistency. 
In contrast, using only edge attributes leads to a relative MAE decline of about 20\% and a high loss of JM similar as for the case without edge attributes. This indicates that edge attributes alone provide information about the coupling between nodes, but do not sufficiently characterize the thermal response of the rooms themselves. Its lower performance relative to the attribute-free version may also suggest that interaction-specific characterization is insufficient without adequate context about the connected nodes and may even deteriorate performance by introducing additional model complexity.

\subsubsection{Physical constraints ablation}
\begin{figure}[h]
	\centering
	\includegraphics[width=1.0\linewidth]{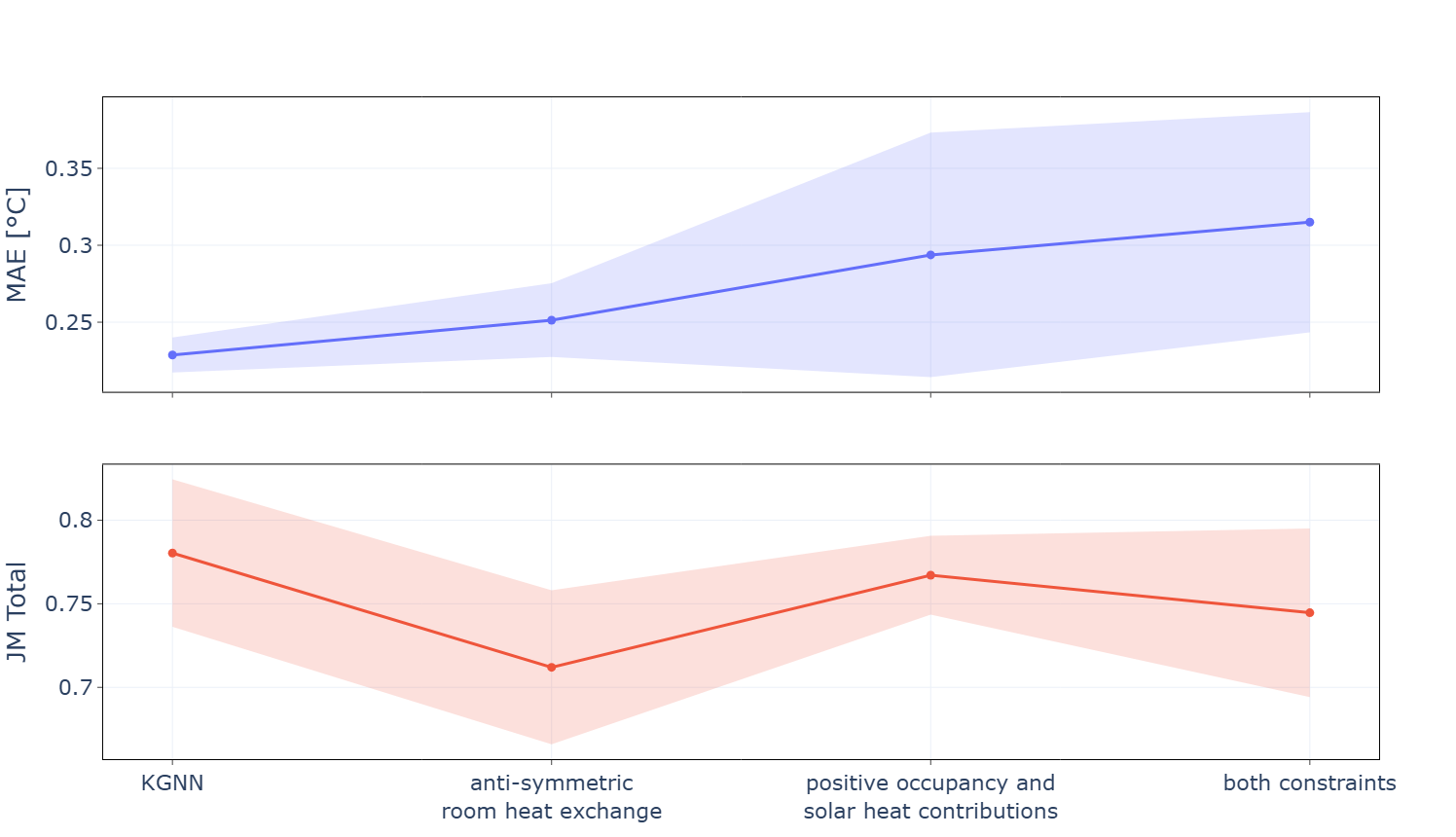}
	\caption{Ablation of additional physical constraints in the low data availability experiment, showing the mean performance and variance across seeds.} \label{fig:constraining_ablation}
\end{figure}

We explore additional physical constraints to assess the trade-off between physical consistency and model flexibility. The first variant includes constraining the heat exchange between rooms to be anti-symmetric with the help of a Deep Set formulation \cite{zaheer_deep_2017}. In this version, the corresponding graph message and heat contribution for two room nodes $i$ and $j$ read

\begin{equation}
\begin{aligned}
        m_{ij}^k =& \sum_{\substack{i\to j\\ j\to i}}
\Psi_{\mathrm{Room}}^k\left(
    {n}_{i}^{k},
    {n}_{j}^{k},
    {e}_{ij}^{k},
    T_i^{k},
    T_j^{k},
    (\Delta T_{ij}^{t})^2
\right) \\
q_{ij}^k =& \Theta_{\mathrm{Room}}\left(m_{ij}^{k}\right) \operatorname{sign}(T_i^k - T_j^k)\vphantom{\displaystyle \Psi\sum_{\substack{i\to j\\ j\to i}}}\\
\end{aligned}
\end{equation}

where the sum in the graph message ensures permutation invariance of the inputs and consequently symmetry with respect to exchanging the rooms. Afterwards, the sign function of the temperature difference in the heat contribution equation guarantee an anti-symmetry of the message direction.
The second version involves constraining the occupancy and solar heat contribution to be positive with a Softplus function. For source node $i$ and room node $j$, the heat contribution equation in this version can be written as

\begin{equation}
     q_{ij}^k = \begin{cases}
         \xi \left(\Theta_{\mathrm{Sol}}\left(m_{ij}^{k}\right) \right) \\
         \xi \left( \Theta_{\mathrm{Occ}}\left(m_{ij}^{k}\right) \right)
     \end{cases}
\end{equation}

where $\xi$ is the Softplus function.
In the third version, we combine both constraints in the \gls*{kgnn} model. \\
The results for the constraint variants are given in Figure~\ref{fig:constraining_ablation}, showing mean performance and variance of MAE against total JM as before for the attribute ablation. We observe that on average, further constraining \gls*{kgnn} leads to a considerable loss in MAE for all variants. In terms of JM, the positivity constraint for occupancy and solar gain incur the smallest JM loss of about 2\%.
The anti-symmetric constraint causes the smallest MAE degradation among the constrained variants, suggesting that room-to-room heat-exchange anti-symmetry is the least restrictive physical prior in terms of predictive performance. However, it leads to a reduction in JM of around 7\%. This can partially be traced back to a considerable loss of JM for the interaction with adjacent temperatures displayed in Appendix \ref{fig:constraining_ablation_individual}. A possible explanation is that this variant only constrains the directional structure of pairwise heat flow, not the local monotone sensitivity of the learned prediction with respect to neighboring room temperatures.
In case of positive constrained variant, forcing solar/occupancy heat contributions to be positive may constrain the solution space considerably and remove useful compensation mechanisms to absorb unmodeled effects.

\subsubsection{Source specialization ablation}

\begin{figure}[h]
	\centering
	\includegraphics[width=1.0\linewidth]{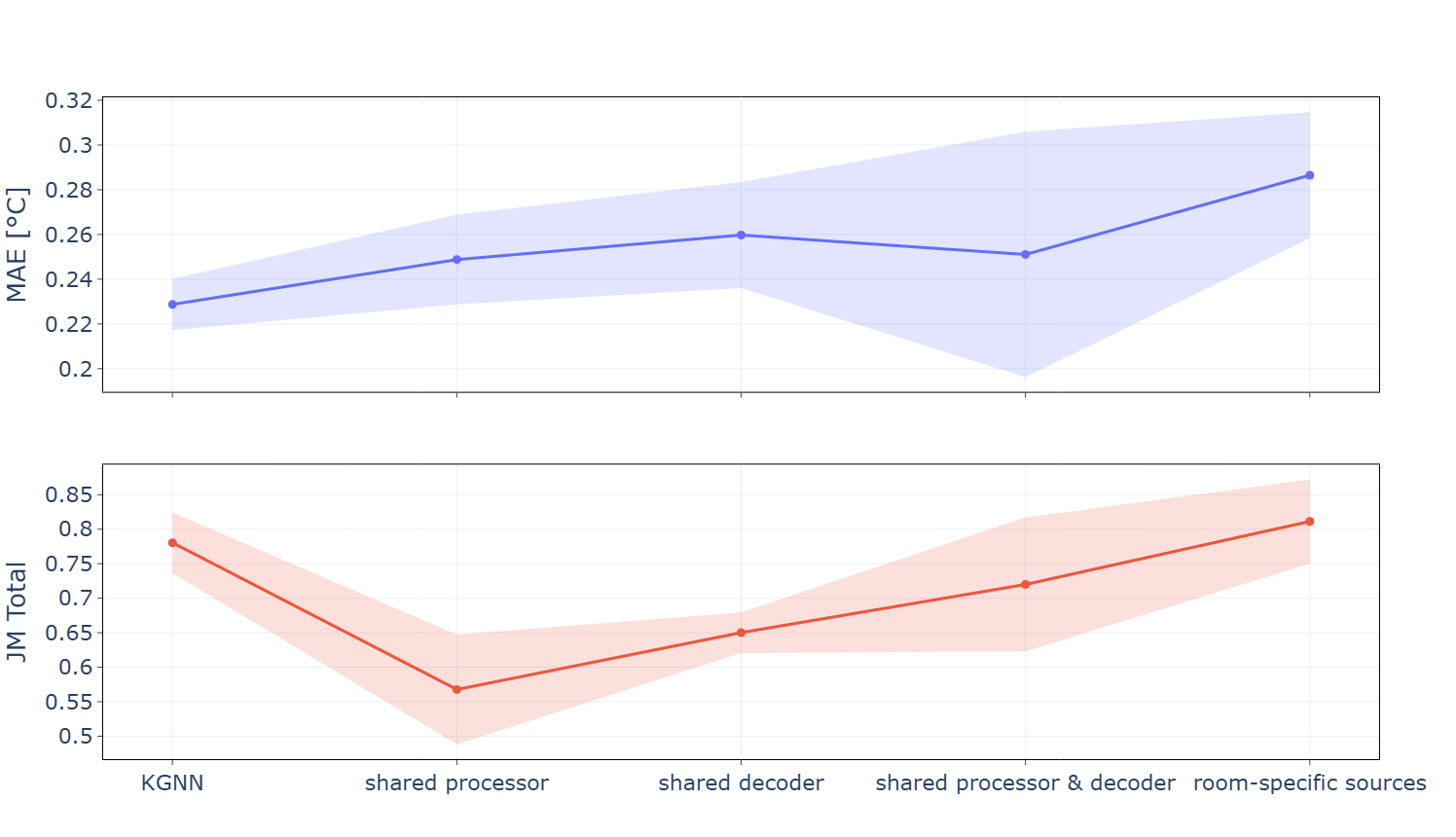}
	\caption{Ablation of source specialization in processor and decoder as well as cross-room parameter sharing, showing the mean performance and variance across seeds.} \label{fig:module_ablation}
\end{figure}

KGNN learns a separate function for each thermal source and estimates its parameters jointly from measurements across rooms. This design allows observations from multiple rooms to inform the relationship learned for a given source. 
We therefore test whether KGNN benefits from learning a separate function for each source type and from sharing that function across rooms in terms of MAE and JM in Figure \ref{fig:module_ablation}. All ablated variants use the same encoder architecture, room-to-room interaction architecture, and temperature update. In the default KGNN, each source type has its own processor and decoder, whose weights are shared across receiving rooms. 
To assess source specialization, we share the processor ("shared processor"), the decoder ("shared decoder"), or both ("shared processor \& decoder") across source types. We notice that sharing the processor leads to a relative MAE loss of around 9\% and a large drop in JM of 21\% on average. Sharing only the decoder further deteriorates MAE, but improves on JM. Having a shared processor and decoder leaves a relative MAE loss of almost 10\% MAE and 5\% JM on average, also displaying a large variance across seeds. One possible explanation is that source-specific parameters allow the model to learn how each thermal contribution depends on its driving variables more efficiently.\\
To assess cross-room sharing, we instead assign a separate processor–decoder pair to each source–room pair ("room-specific sources"). We observe that the MAE decreases almost 25\% in relation to default KGNN on average, but the JM has only a minor improvement of 3\%. One possible explanation for this phenomenon is that pooling observations across rooms helps estimate the magnitude of source responses. These comparisons favor learning one function per source type and sharing it across rooms for temperature prediction in the our case.

\subsubsection{Thermal interaction interpretation}
\begin{figure}[h]
	\centering
	\includegraphics[width=1.0\linewidth]{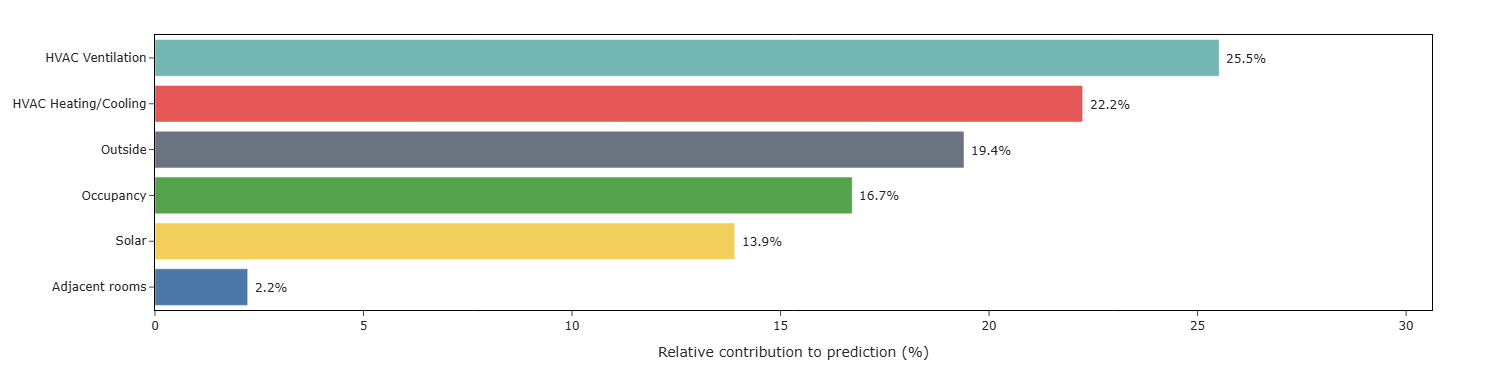}
	\caption{Ranked bar plot of the overall relative attribution to the prediction of each interaction in \gls*{kgnn} averaged across seeds.} \label{fig:contribution_pie_plot_overall}
\end{figure}

\begin{figure}[h]
	\centering
	\includegraphics[width=1.0\linewidth]{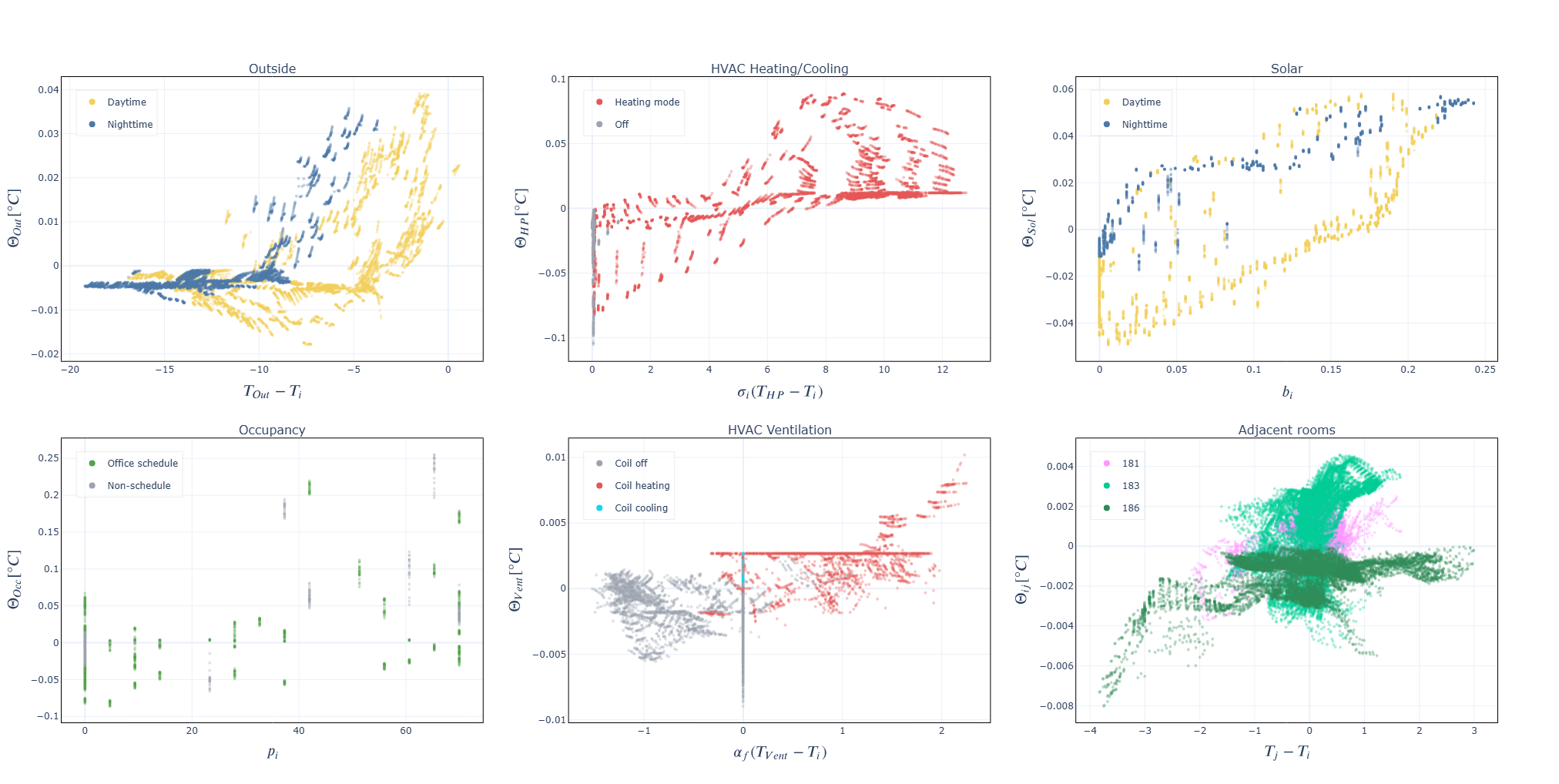}
	\caption{Contribution plot using seed 0 for an example room in the unit center with centered interaction contribution on y-axis and thermal driver on x-axis. The subplots are shown for outside, heating/cooling, solar, occupancy, ventilation, inter-room interaction and colored according to a context variable relevant to the respective interaction.} \label{fig:contribution_plot_182}
\end{figure}

We analyze the learned heat contributions of individual thermal interactions to assess whether the \gls*{kgnn} develops a physically interpretable internal representation of building dynamics. Since the training loss is based on room-temperature measurements and constrains the combined effect of these contributions, different allocations across interactions can potentially be non-unique. Nevertheless, examining the individual contributions allows us to assess whether their temporal patterns are consistent with the expected behavior of the corresponding thermal interactions.
In Figure~\ref{fig:contribution_pie_plot_overall}, we show the overall attribution percentage over the test set of the corresponding interactions averaged across the three seeds.
We observe that the combined HVAC has the highest share of 47.7\%, followed by outside temperature with 19.4\%, Occupancy with 16.7\%, solar radiation with 13.9\% and finally adjacent rooms with 2.22\%.
The largest share assigned to HVAC-related interactions is physically plausible for an office unit, where active conditioning is expected to dominate short-term room temperature dynamics, and is also supported by the high HVAC activity during March 2022 demonstrated in Figure~\ref{fig:sensor_plot_march}.
The outside interaction contributing about 19\% appears reasonable thanks to the large outdoor facing walls with windows in each room and the moderate temperatures in March.
The attribution of occupancy with about 17\% may be possible, but looks slightly overestimated for office-related activities.
Solar gains attribution of about 14\% is plausible given the 40.57\% window-to-wall ratio of the office unit. Even though most rooms face north-east, the large glazing area allows morning and diffuse solar gains to affect room temperatures.
Adjacent-room exchange contributes only about 2\%. This low share is physically sensible because neighboring office rooms are usually operated under similar schedules and setpoints, so inter-room temperature differences are often small.\\
We also inspect the learned relationships for each interaction in Figure~\ref{fig:contribution_plot_182}, where we plot the thermal driver against the internal model contribution per interaction converted back to temperature domain for an example room in the unit center. We center the y-axis of each subplot to better visualize the learned interactions, as the absolute level of an individual contribution is not necessarily identifiable or directly physically interpretable, whereas its relative variation can be analyzed more meaningfully. In the subplots, we choose the daytime coloring to be from 06:00 to 18:00 and the nighttime coloring from 18:00 to 06:00.\\
The learned outside interaction in the upper left subplot exhibits an overall increasing response to the outdoor–indoor temperature difference, consistent with the expected direction of conductive heat exchange. The distinct branches and day/night-time separation indicate that the learned contribution is additionally conditioned on the thermal state and historical context. In case of day/night samples, similar outdoor-indoor temperature differences can occur during different phases of the diurnal temperature cycle and therefore correspond to different preceding thermal histories.\\
In the upper center subplot, the learned HVAC heating/cooling interaction also displays an overall increasing response to the HVAC driving term, aligned with the expected heating behavior. The presence of several distinct branches for similar driving term inputs suggests that the learned contribution is conditioned on the system state and historical information, for example if the system has recently switched on, has been heating for some time, or is approaching a new thermal state. The points with the system being off are concentrated in a narrow region around zero driving force, suggesting that the model distinguishes the inactive HVAC regime from active heating.\\
The learned solar interaction in the upper right subplot demonstrates a nonlinear but predominantly monotonic relationship with light illuminance and displays a clear distinction between daytime and nighttime operating regimes. The distinct day/night-time branches likely arise from the historical input window, since the same instantaneous solar input can be preceded by substantially different solar trajectories depending on the time of day.\\
In the lower left subplot, the learned occupancy contribution generally increases toward higher occupancy levels, in line with the expected effect of internal heat gains. However, the substantial variation in contribution for identical instantaneous occupancy values indicates that the learned interaction also depends on historical and contextual information. In particular, the y-axis spread observed at zero occupancy suggests that the contribution cannot be interpreted as a purely instantaneous mapping from occupancy to heat gain, but could also reflect compensatory or unobserved effects. Note that we also see  activity during non-schedule hours.\\
The learned ventilation interaction in the lower center subplot shows a generally increasing response to the ventilation driving term during heating operation, accordant with the expected thermal effect of warmer supply air. The separation around zero driving term between operating modes signals that the \gls*{kgnn} can distinguish the ventilation regimes: ventilation with coil heating, ventilation with coil cooling or ventilation only. The distinct branches suggest that the learned contribution is conditioned on operating state and historical context. The coil cooling instances are only sparsely represented in the analyzed period, which limits their interpretation. The nearly constant line around 0.003 relative change of contribution during coil heating operation hints at a learned constant offset.\\
In the lower right subplot, the learned adjacent-room interactions reveals room-specific and nonlinear responses to inter-room temperature differences. Several branches follow the expected qualitative tendency of larger contributions for warmer neighboring rooms, while substantial variation for identical temperature differences implies that the learned exchange is conditioned on room characteristics and historical context.

\section{Discussion}
Our results indicate that a physical bias such as a graph structure and physical knowledge can be advantageous for situations with real-world data.
A controlled evidence of the graph structure benefit is the comparison between LSTM and LSTM-GCN across the three experiments: While the additional graph greatly improves spatial thermal structure (TGVR), it also boosts prediction accuracy (MAE) and prediction shape agreement (Pearson correlation). However, we also observe that for long horizon rollouts, the graph structure appears to introduce a larger error accumulation affecting stability.
The advantage of integrating physical knowledge can be beneficial, but depends on the integration mechanism. In the three experiments, PCNN and \gls*{kgnn} are outperforming the purely data-driven FFNN and LSTM in terms of predictive accuracy and spatiotemporal consistency, especially in the cross-operation generalization experiment thanks to lower bias. In contrast, PCGNN struggles to compete with the purely data-driven models. We trace this back to the difference in formulation. It appears that a residual approach in PCNN and a nonlinear graph-based ODE approach in \gls*{kgnn} lead to better performance - a more restrictive first-order response form in PCGNN.
In case of physical response consistency, the picture is more nuanced. While some monotonicity relationships are adhered thanks to their design such as the RC model or PCNN, we observe that less restricting formulations do not necessarily translate to a lower Jacobian monotonicity. \gls*{kgnn} for example, showcases a high Jacobian monotonicity for outside temperature, solar radiation and supply temperature, without further constraining the individual interactions. The purely data-driven FFNN and LSTM also exhibit high Jacobian monotonicities for outside temperature and adjacent rooms. We interpret that fully or partly data-driven models are capable of learning such monotonic relationships from data to a high degree without specific restrictions. \\
The experiments show that the combination of graph structure, graph attributes and ODE structure combined in \gls*{kgnn} produces the best balance between predictive accuracy as well as spatiotemporal consistency and physical response consistency. As the ablation shows, further physical restrictions primarily come with sacrifice in predictive accuracy and only minimal gains physical response consistency. In addition, the heat balance structure allows for a model interpretation broken down by interaction type, and \gls*{kgnn} shows plausible overall relative interaction contributions. 
Nevertheless, we see two limitations emerge. 
First, for long horizon rollout, \gls*{kgnn} still outperforms other methods in terms of prediction shape agreement (Pearson correlation), thermal structure (TGVR) and temperature variability (CVR) but experiences a lower predictive accuracy due to error accumulation. Since time-stepper models like PCNN show a similar effect, we trace this back to the time-stepper formulation, which is more sensitive to error accumulation.
Second, even though \gls*{kgnn} displays the best performance in the high data availability experiment thank to its graph-based formulation, the room adjacency structure has only marginal predictive contribution. We discern two possible explanations for this phenomenon. On the one hand, the median temperature difference over the whole year is small, complicating the identification of adjacent room contributions. On the other hand, we speculate that the abundance of data favors the identification of temperature dynamics from exogenous interactions and lowers the importance of adjacent contributions.\\
Another discussion point is the fairness of method comparison. Although we sought to establish a consistent evaluation framework, a fully controlled comparison between methods remains challenging. Published physics-informed approaches such as PCNN or PCGNN differ in their experimental settings, mathematical formulations, input representations, and scaling strategies. Moreover, the model formulation is oftentimes tailored to the measurement configuration in its original study. Consequently, retaining the original formulation can limit comparability, whereas adapting it to a shared framework may alter its intended behavior.
To address this trade-off, we included both baseline implementations that closely follow the published formulations and a variant adapted to our common modeling framework. This provides complementary perspectives on baseline performance, balancing fidelity to the original methods with consistency across the evaluated approaches. Nevertheless, this strategy does not eliminate all setup-dependent influences, and the reported results should therefore be interpreted as a comparison of the evaluated implementations under the conditions considered in this study, rather than as a  ranking of the underlying methods across experimental settings.

\section{Conclusion}
In this study, we propose the \acrlong*{kgnn}, a physics-informed graph neural network based on a non-linear heat balance formulation with interaction-specific parametrization. We evaluated our method under varying data availability and operating conditions, comparing its predictive accuracy and physical consistency with those of different baseline models.
The results show that graph structure and physical knowledge can be advantageous for situations with real-world data, but their benefits strongly depends on the integration mechanism. Overly constraining a physics-informed model can compromise predictive accuracy without necessarily improving its physical consistency in terms of input-output monotonicity. Less constrained models are still capable of learning such monotonic relationships from data directly to a high degree. The formulation of our proposed method strikes a balance between flexibility and physical inductive bias: Structural constraints of the heat balance, graph structure and the interaction-specific formulation ground the learned dynamics in the underlying physics, while retaining sufficient freedom to accurately fit real-world data. The graph modeling itself structures the learning problem, supports interaction-specific parametrization and enables the integration of physical attributes. In the results, this leads to an improvement in predictive accuracy and spatial thermal structure. Nevertheless, the inter-room adjacency structure has marginal predictive contribution when data is highly available, indicating that data abundance favors the identification of temperature
dynamics from exogenous interactions. 
Future investigations could extend the experiments to a larger scale by including more buildings and a broader range of building types beyond the office sector.
An alternative research direction could extend the framework to jointly model multiple effects such as indoor temperature, CO\textsubscript{2} concentration, and humidity to capture interactions between thermal dynamics, occupancy, ventilation, and indoor air quality and provide a more comprehensive representation of building operation. In addition, the thermal interaction formulation could be extended to support different number of input variables, such as taking into account not only outside temperature for the outside interaction, but also wind speed, humidity and other factors.

\printcredits

\section*{Data availability}
The code will be publicly available at the \href{https://github.com/Leo-VK/kgnn}{GitHub repository}.

\section*{Acknowledgement}
We thank all involved members from the Urban Energy Systems Laboratory (UESL) at Empa, Intelligent Maintenance and Operations Systems Laboratory (IMOS) at EPFL and the Scalable Optimization, Learning, And Robustness for Intelligent Systems Laboratory (SOLARIS) at Johns Hopkins University. This project is funded by Empa research \& development grant 5213.00276.

\bibliographystyle{elsarticle-num}

\bibliography{cas-refs}

\clearpage
\appendix

\section{Additional results}

\FloatBarrier

\begin{figure}[h]
	\centering
	\includegraphics[width=1.0\linewidth]{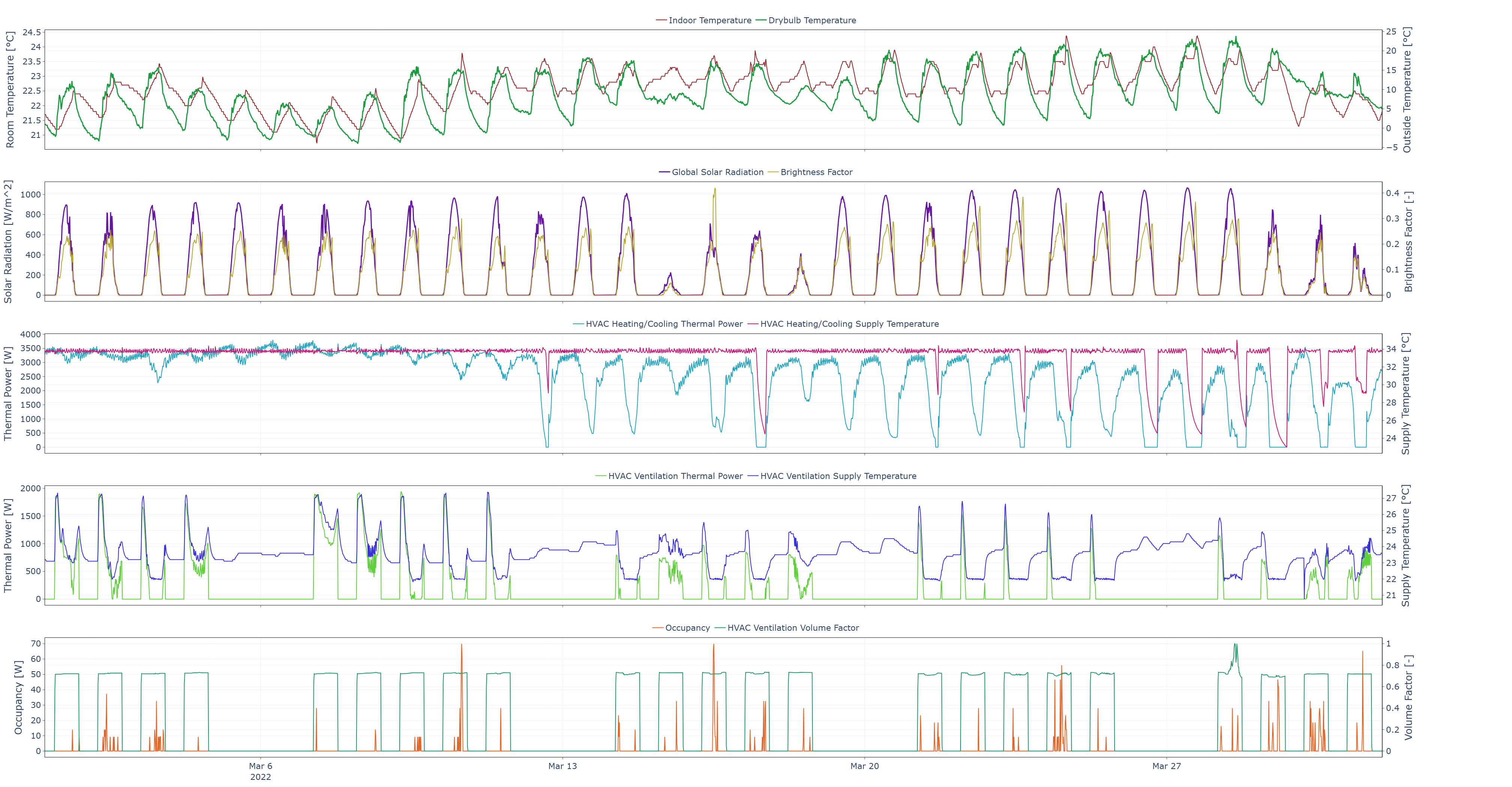}
	\caption{Subset of features plotted over time in March 2022 for an example room on the outer right end of the unit.}
	\label{fig:sensor_plot_march}
\end{figure}

\begin{figure}[h]
	\centering
	\includegraphics[width=1.0\linewidth]{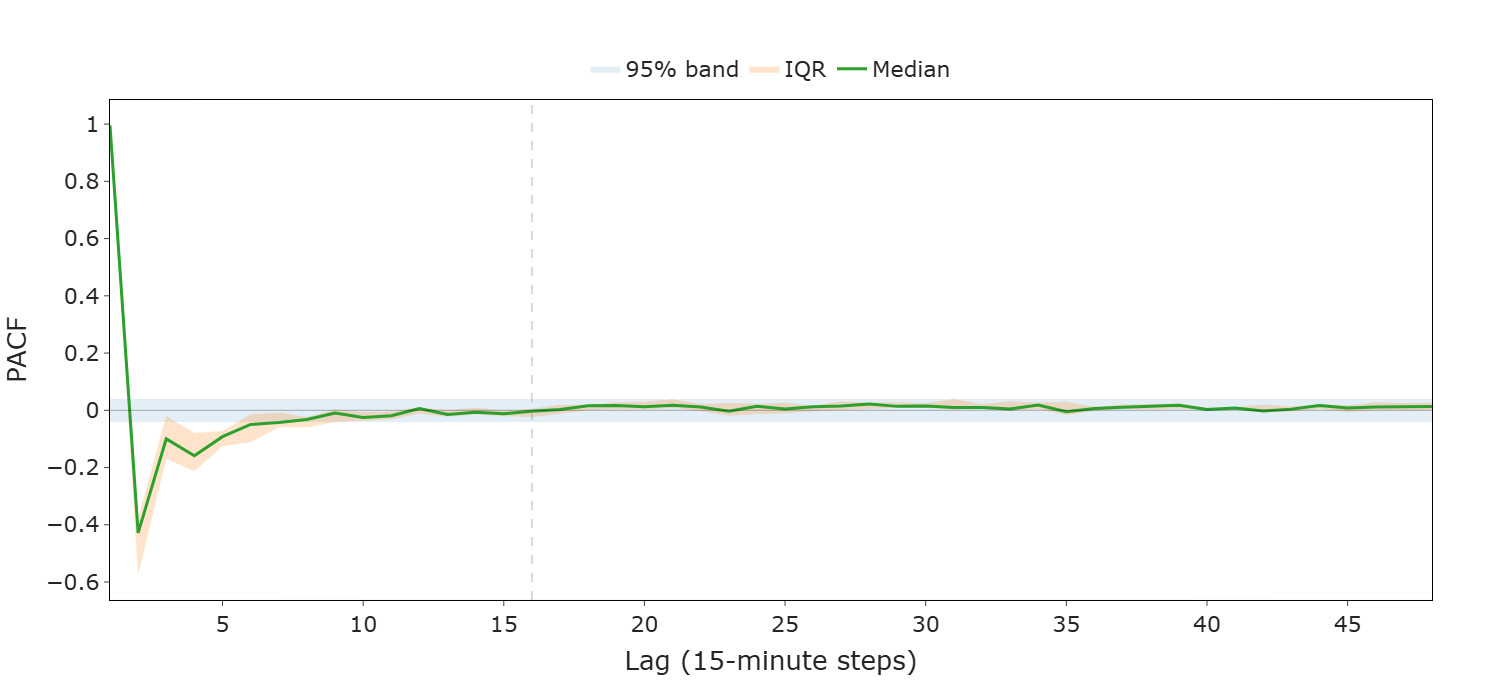}
	\caption{Exemplary partial autocorrelation function (PACF) plot calculated on the training data in the low data availability scenario for window size selection. We plotted the inter-quantile range (IQR) and median across all room temperatures, as well as the 95\% confidence band. The vertical line indicates the 16th lag, where the median crosses the x-axis. For the other experiments, the PACF plot exhibited the same behavior.}
	\label{fig:pacf_plot}
\end{figure}

\begin{table}
    \centering
    \caption{Data statistics across rooms for various time spans used in the experiment}
    \begin{tabular}{lcc}
    \toprule
    Time span & Mean $ \Delta T [^\circ C]$ & Median $ \Delta T [^\circ C]$ \\
    \midrule
    March 2022 & 0.047 & 0.027 \\
    February 2022 - January 2023 & 0.037 & 0.007  \\
    \bottomrule
    \end{tabular}
    \label{tab:data_statistics}
\end{table}

\begin{table}[h]
    \centering
    \caption{Predictive accuracy and spatiotemporal consistency metrics on test set using a one-step loss and seed 0.}
\begin{tabular}{lrrrr}
\toprule
Model & $\mathrm{RMSE}\,[^\circ C]\downarrow$ & $\mathrm{MAE}\,[^\circ C]\downarrow$ & $\mathrm{TGVR}\,[\%]\downarrow$ & $\mathrm{Pearson}\uparrow$ \\
\midrule
FFNN & 0.56 & 0.40 & 21.98 & 0.77 \\
LSTM & 0.61 & 0.44 & 21.40 & 0.73 \\
LSTM-GCN & 0.65 & 0.34 & 8.84 & 0.78 \\
RC & 0.67 & 0.45 & 11.29 & 0.76 \\
PCNN & 0.51 & 0.35 & 12.05 & 0.84 \\
PCNN* & 1.24 & 0.91 & 21.24 & 0.44 \\
PCGNN & 0.67 & 0.42 & 14.40 & 0.71 \\
PCGNN* & 0.67 & 0.44 & 18.75 & 0.71 \\
\gls*{kgnn} & 0.37 & 0.24 & 4.62 & 0.91 \\
\bottomrule
\end{tabular}
    \label{tab:one_step_training}
\end{table}

\begin{table}[h]
    \centering
    \caption{Predictive accuracy and spatiotemporal consistency metrics on test set using a multi-step loss and seed 0. Note that PCGNN\* is not able to converge, indicated by NA.}
\begin{tabular}{lrrrr}
\toprule
Model & $\mathrm{RMSE}\,[^\circ C]\downarrow$ & $\mathrm{MAE}\,[^\circ C]\downarrow$ & $\mathrm{TGVR}\,[\%]\downarrow$ & $\mathrm{Pearson}\uparrow$ \\
\midrule
FFNN & 0.56 & 0.39 & 21.78 & 0.79 \\
LSTM & 0.64 & 0.44 & 21.28 & 0.74 \\
LSTM-GCN & 0.59 & 0.42 & 12.01 & 0.79 \\
RC & 2.62 & 1.59 & 24.43 & 0.49 \\
PCNN & 0.57 & 0.39 & 19.43 & 0.79 \\
PCNN* & 1.17 & 0.86 & 23.68 & 0.55 \\
PCGNN & 0.81 & 0.47 & 18.01 & 0.56 \\
PCGNN* & NA & NA & NA & NA \\
\gls*{kgnn} & 0.55 & 0.38 & 11.69 & 0.82 \\
\bottomrule
\end{tabular}
    \label{tab:multi_step_training}
\end{table}

\begin{figure}[h]
	\centering
	\includegraphics[width=1.0\linewidth]{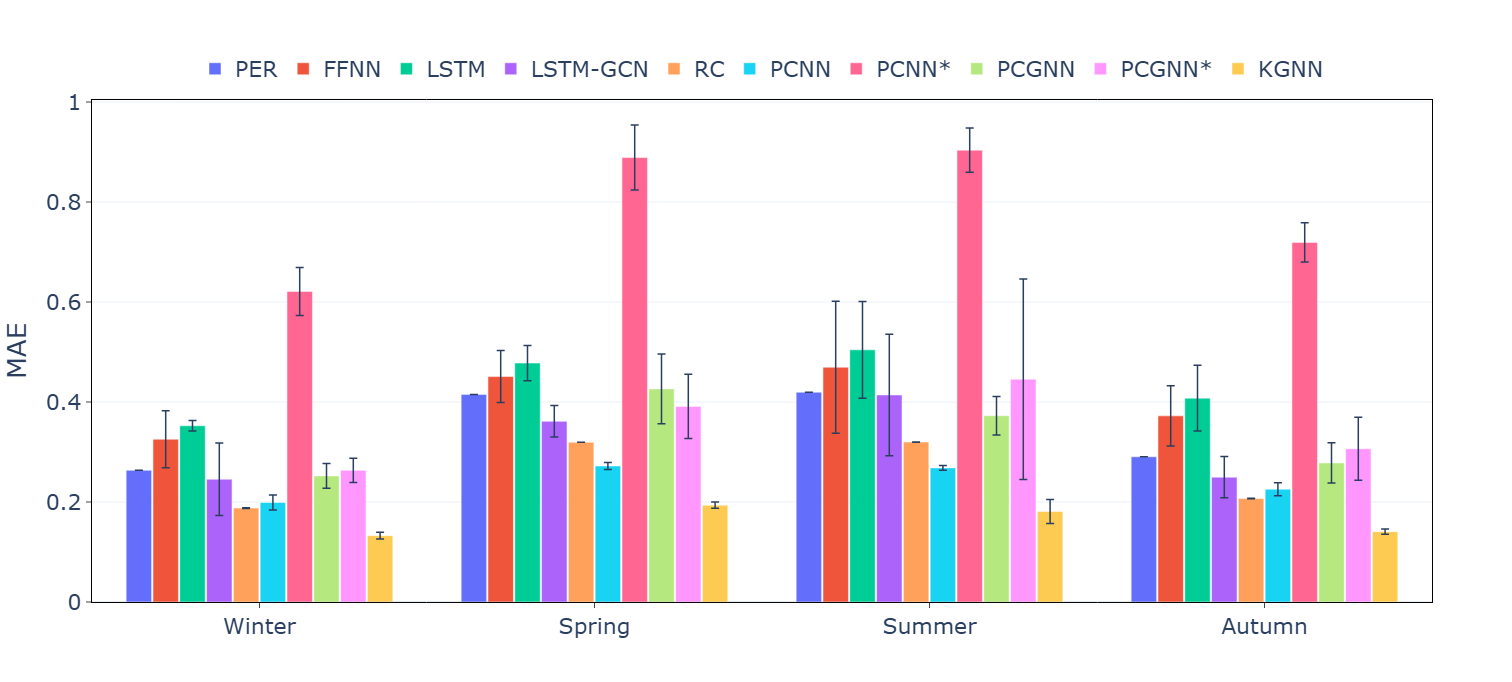}
	\caption{Seasonal MAE plot for all models with seed variance shown as whiskers in the high data availability experiment.} \label{fig:seasonal_error_plot_mae_2years}
\end{figure}

\begin{figure}[h]
	\centering
	\includegraphics[width=1.0\linewidth]{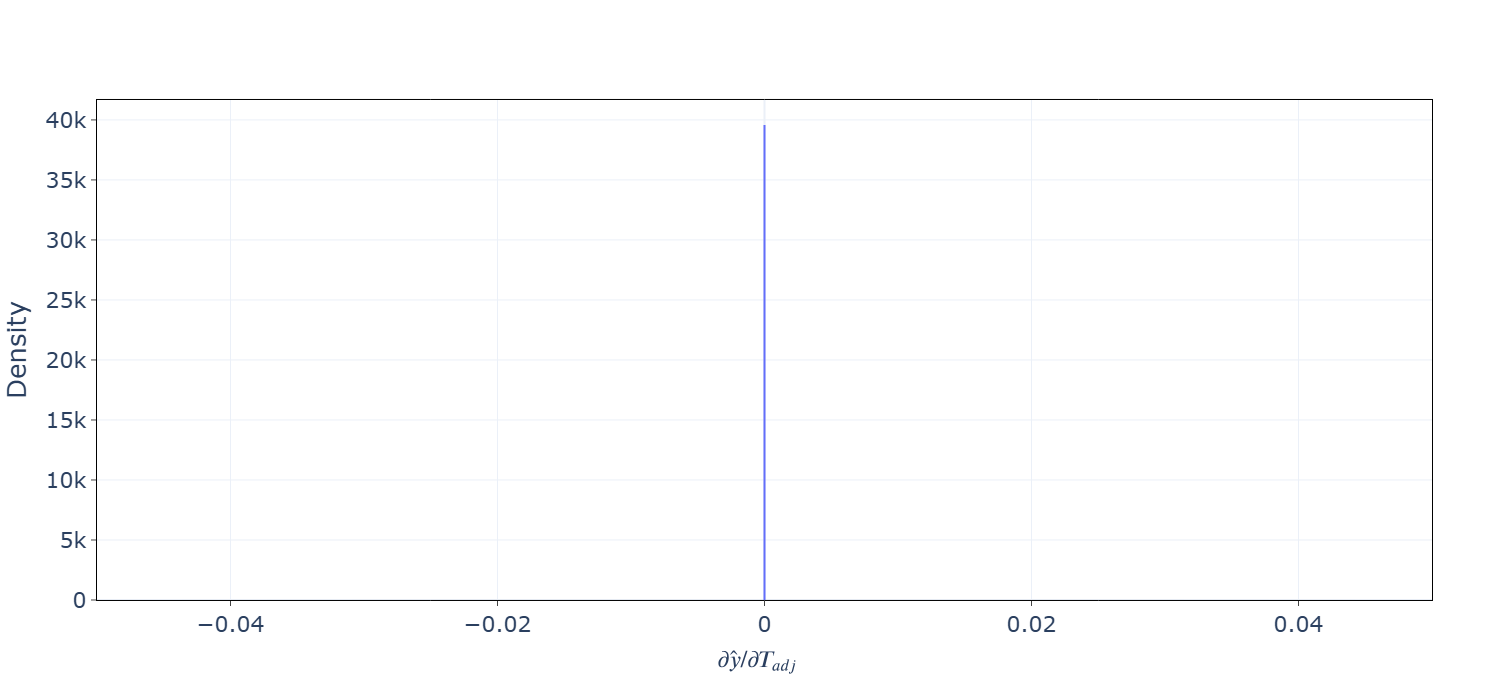}
	\caption{Density of the input-output sensitivity of adjacent room temperatures.} \label{fig:jacobian_adjacency_distribution_2years}
\end{figure}

\begin{figure}[h]
	\centering
	\includegraphics[width=1.0\linewidth]{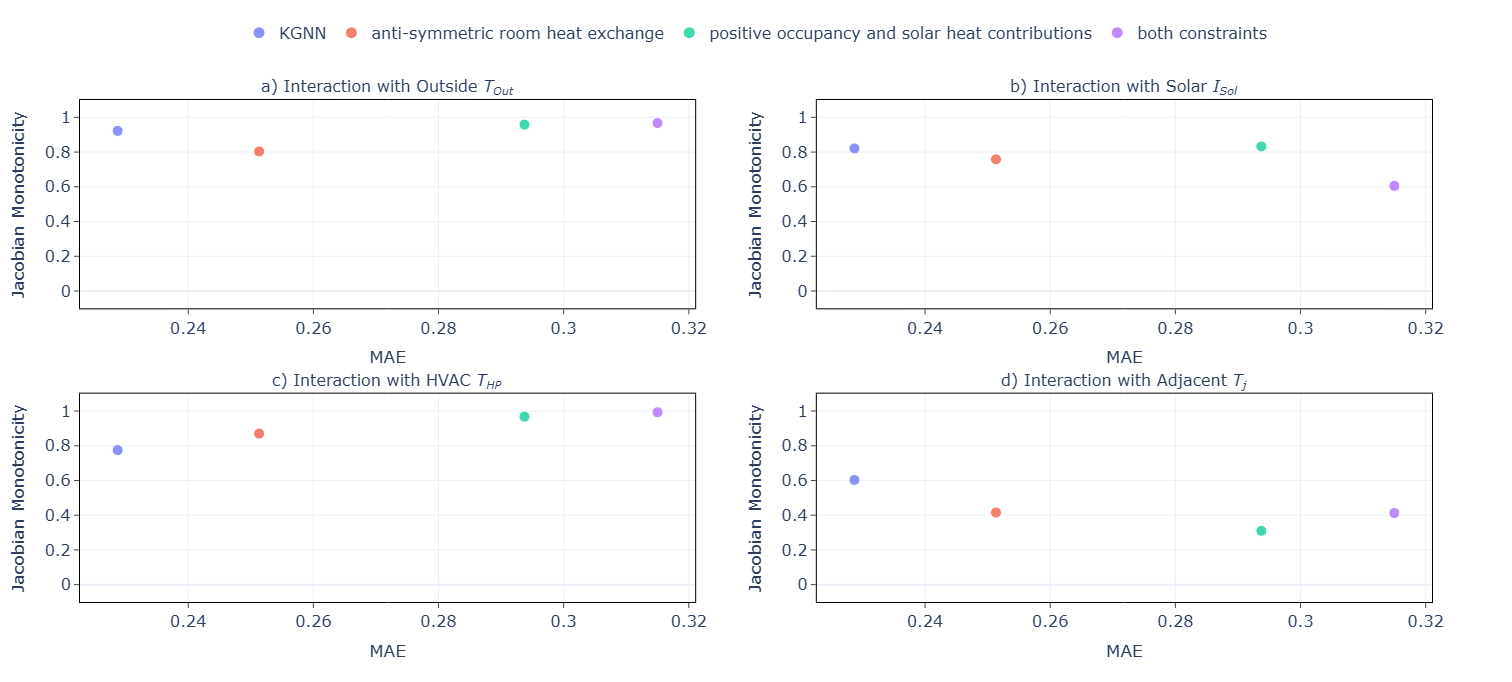}
	\caption{Ablation of additional physical constraints in the low data availability experiment, showing the mean performance across seeds for MAE and JM.} \label{fig:constraining_ablation_individual}
\end{figure}

\begin{table}[h]
\centering
\caption{Comparison between KGNN and ablation without room-to-room edges in the high data availability experiment. To assess whether the value of adjacency depended on the initial thermal conditions, we stratify the test forecasts by the temperature of each room relative to its neighbors. Using the last observed temperatures before that forecast, we calculate the largest absolute difference between the target room and any directly adjacent room in the original building graph. We classify a difference as large if it exceeds the 90th percentile of this quantity in the training set (1.747 °C). Afterwards, we divide the large-gap forecasts into two groups according to whether the target room is warmer or cooler than the unweighted mean of its neighbors at forecast start. The warmer group has a sample size of 15'156, while the cooler group has a sample size of 20'274.}
\begin{tabular}{llrrrrrrrr}
\toprule
Model & Group & MAE & RMSE \\
\midrule
KGNN & warmer & 0.21 & 0.33 \\
w/o room-to-room edges & warmer & 0.22 & 0.34 \\
\midrule
KGNN & cooler & 0.21 & 0.34 \\
w/o room-to-room edges & cooler & 0.20 & 0.31 \\
\midrule
KGNN & overall & 0.16 & 0.26 \\
w/o room-to-room edges & overall & 0.16 & 0.25 \\
\bottomrule
\end{tabular}
    \label{tab:room2room_ablation}
\end{table}

\end{document}